\documentclass[
notitlepage,
floatfix,
aps,
pra,
reprint,
onecolumn,
superscriptaddress,
nofootinbib,
]{revtex4-2}
\usepackage[utf8]{inputenc}

\usepackage{physics}
\usepackage[caption=false]{subfig}
\usepackage[dvipdfmx]{graphicx}
\usepackage{array}
\usepackage{verbatim}
\usepackage{amsmath,amsfonts,amssymb,amscd,mathtools}
\usepackage{amsthm}
\usepackage{tabularx}
\usepackage{enumerate}
\usepackage{enumitem}
\usepackage{dsfont}
\usepackage{microtype}
\usepackage{hyperref}
\usepackage[dvipsnames]{xcolor}
\hypersetup{
    bookmarksnumbered=true, 
    unicode=false, 
    pdfstartview={FitH}, 
    pdftitle={}, 
    pdfauthor={}, 
    pdfsubject={}, 
    pdfcreator={}, 
    pdfproducer={}, 
    pdfkeywords={}, 
    pdfnewwindow=true, 
    colorlinks=true, 
    linkcolor=NavyBlue, 
    citecolor=NavyBlue, 
    filecolor=NavyBlue, 
    urlcolor=NavyBlue 
}
\usepackage{tikz}
\usepackage[lmargin=.7in,rmargin=.7in,tmargin=.7in,bmargin=1in]{geometry}
\usepackage{newtxtext,newtxmath}
\usepackage{cleveref}
\usepackage{booktabs}

\newcommand{\eq}[1]{(\hyperref[eq:#1]{\ref*{eq:#1}})}

\renewcommand{\sec}[1]{\hyperref[sec:#1]{Section~\ref*{sec:#1}}}
\newcommand{\thrm}[1]{\hyperref[thrm:#1]{Theorem~\ref*{thrm:#1}}}
\newcommand{\lemm}[1]{\hyperref[lemm:#1]{Lemma~\ref*{lemm:#1}}}
\newcommand{\prop}[1]{\hyperref[prop:#1]{Proposition~\ref*{prop:#1}}}
\newcommand{\corr}[1]{\hyperref[corr:#1]{Corollary~\ref*{corr:#1}}}
\newcommand{\fig}[1]{\hyperref[fig:#1]{~\ref*{fig:#1}}}
\newcommand{\deff}[1]{\hyperref[deff:#1]{~\ref*{deff:#1}}}

\newcommand{\mN}{\mathcal{N}}

\newcommand{\mT}{\mathcal{T}}
\newcommand{\mD}{\mathcal{D}}

\newcommand{\mH}{\mathcal{H}}

\newcommand{\mB}{\mathcal{B}}

\DeclareMathOperator{\id}{id}

\renewcommand{\ket}[1]{|{#1}\rangle}
\renewcommand{\bra}[1]{\langle{#1}|}
\renewcommand{\braket}[2]{\langle{#1}|{#2}\rangle}
\renewcommand{\ketbra}[2]{|{#1}\rangle\!\langle{#2}|}

\newcolumntype{L}[1]{>{\raggedright}p{#1}}
\newcolumntype{C}[1]{>{\centering}p{#1}}
\newcolumntype{R}[1]{>{\raggedleft}p{#1}}
\newcolumntype{D}{>{\centering\arraybackslash}X}

\DeclareMathOperator{\fidelity}{F}

\allowdisplaybreaks[4]

\newcommand{\leqby}[1]{\overset{\eqref{#1}}{\leq}}

\DeclareMathOperator{\rk}{rank}
\DeclareMathOperator{\supp}{supp}
\DeclareMathOperator{\lo}{\mathrm{LO}}

\theoremstyle{plain}
\newtheorem{theorem}{Theorem}
\newtheorem{lemma}[theorem]{Lemma}
\newtheorem{corollary}[theorem]{Corollary}

\theoremstyle{definition}
\newtheorem{definition}[theorem]{Definition}

\theoremstyle{remark}
\newtheorem{conjecture}{Conjecture}
\newtheorem{remark}[conjecture]{Remark}

\begin{document}

\title{Entanglement formation under local operations and restricted communication in infinite dimension}
\author{Kohdai Kuroiwa}
\affiliation{Institute for Quantum Computing and Department of Combinatorics and Optimization, University of Waterloo, Ontario, Canada, N2L 3G1}
\affiliation{Perimeter Institute for Theoretical Physics, Ontario, Canada, N2L 2Y5}

\begin{abstract}
We prove that the entanglement formation cost under local operations and negligible communication equals the regularized entanglement of purification for any infinite-dimensional bipartite state with finite entropy on at least one subsystem.
In entanglement formation, two parties prepare many copies of a target bipartite state from Bell pairs.
Under local operations and classical communication (LOCC), classical communication is assumed to be free and unrestricted.
This assumption may be unrealistic when communication resources are limited.
In finite dimensions, \href{https://doi.org/10.1063/1.1498001}{Terhal, Horodecki, Leung, and DiVincenzo (2002)} studied this task when communication per copy vanishes in the many-copy limit.
They characterized the optimal cost in terms of \textit{entanglement of purification}, which quantifies the minimum amount of pure-state entanglement needed to account for the classical and quantum correlations in a given state.
Many physical systems used to store and transmit quantum information have infinitely many energy levels.
However, the counting arguments and continuity bounds in the finite-dimensional proof do not extend directly to this setting.
In this work, we overcome these difficulties and show that the same characterization holds in infinite dimensions under the stated entropy condition.
We first refine the notion of weak typicality to extend Lo and Popescu's entanglement dilution protocol.
The resulting protocol establishes achievability using only local operations and one-way classical communication at a vanishing rate.
We then prove optimality even when two-way quantum communication is allowed at a vanishing rate.
To this end, we establish one-sided asymptotic continuity of the entanglement of purification under the same entropy condition.
Our results thus establish the fundamental limits of entanglement formation in infinite-dimensional physical systems under stringent communication constraints.
\end{abstract}

\maketitle

\tableofcontents

\section{Introduction}
\label{sec:introduction}

Quantum entanglement~\cite{Horodecki2009} changes what spatially separated quantum devices can accomplish. 
It enables teleportation~\cite{Bennett1993} and dense coding~\cite{BennettWiesner1992}, provides the correlations used in entanglement-based quantum key distribution~\cite{Ekert1991}, and generates global gates between separate quantum processors, a building block of distributed quantum computation~\cite{Eisert2000gates,Main2025}. 
These applications make entanglement a valuable resource whose supply and consumption must be understood.
The supply and consumption of this resource are quantified by two fundamental tasks: distillation and formation.
Entanglement distillation extracts nearly ideal Bell pairs---maximally entangled pairs of qubits---from many copies of a shared state~\cite{Bennett1996,Bennett1996purification,Bennett1996MixedState}. 
Entanglement formation, which is also referred to as entanglement dilution for pure states, asks how many Bell pairs must be consumed to prepare a desired state~\cite{Bennett1996,Lo1999,Hayden2001}. 
They quantify, respectively, the recoverable supply of a standard resource and the expense of producing the states needed for an application.

Both tasks are usually studied under local operations and classical communication (LOCC)~\cite{Chitambar2014LOCC}, with classical messages treated as free. 
Classical communication nevertheless requires both time and energy and can therefore be costly.
Restricting it changes even the preparation of classical correlations: two laboratories can share a random string by sending it, but this option becomes costly when communication is limited and shared randomness is not supplied in advance. 
In such a case, entanglement can therefore be needed to prepare even a state that is itself unentangled.

In 2002, Terhal, Horodecki, Leung, and DiVincenzo characterized the formation task when communication per prepared copy must vanish in the many-copy limit~\cite{Terhal2002}. 
The total communication may grow, but only sublinearly in the number of copies. 
The optimal formation cost is characterized in terms of \emph{entanglement of purification}: the least entanglement in a pure state of the target and additional local systems, from which the target is recovered by discarding those auxiliary systems. 
This characterization accounts for the preparation of both quantum and classical correlations.
Restricting communication can substantially increase the entanglement cost.
There exist families of states whose ordinary entanglement cost under LOCC is at most one Bell pair per copy, whereas their cost with vanishing communication per copy grows logarithmically with the local dimension~\cite{ChristandlWinter2005}.
Thus, as the dimension increases, the communication restriction can impose an arbitrarily large additional entanglement cost.

The characterizations discussed above concern finite-dimensional systems. 
However, the physical systems carrying quantum information need not be finite dimensional. 
For example, in optical implementations, a mode of light admits arbitrarily many photons, and even finite-energy states can occupy infinitely many photon-number levels.
Bosonic error-correcting codes embed logical qubits in such oscillator systems~\cite{GottesmanKitaevPreskill2001,Mirrahimi2014CatQubits,Michael2016Binomial}, and proposed fault-tolerant photonic architectures use these encodings~\cite{Menicucci2014CVFaultTolerance,Fukui2018AnalogFTQC,Bourassa2021,NohChamberlandBrandao2022}.
Moreover, a rigorous threshold theorem has also been established for GKP-based computation~\cite{MatsuuraMenicucciYamasaki2026}. 
Thus, even when the logical information is described by qubits, its physical protection calls for a theory of the underlying infinite-dimensional system.

A broad theory of infinite-dimensional quantum information has developed to describe these physical settings.
Gaussian quantum information~\cite{BraunsteinVanLoock2005,Weedbrook2012,Adesso2014} provides one important example, with applications to optical teleportation~\cite{BraunsteinKimble1998} and coherent-state quantum key distribution~\cite{GrosshansGrangier2002}.
Recent results on bosonic communication include exact capacity formulas for several channel models~\cite{AdessoLamiGiovannetti2026ClassicalCapacity,ArqandSmith2026Dephasing} and achievable rates at finite blocklength~\cite{MeleBarbarinoGiovannettiFanizza2025FiniteBlocklength}.
More generally, coding theorems for energy-constrained channels cover entanglement-assisted classical communication~\cite{Holevo2004,HolevoShirokov2013} and, under additional entropy assumptions, quantum and private communication~\cite{WildeQi2018}.
Suitable energy constraints also yield continuity bounds for channel capacities~\cite{Shirokov2018,Shirokov2019Channels}, quantum entropies~\cite{Winter2016,Shirokov2023,BeckerDattaJabbourShirokov2024}, and measures of correlation and entanglement~\cite{Shirokov2016,Shirokov2017QCMI,Shirokov2021Multipartite,Shirokov2025Approximation}.
Yamasaki recently extended decoupling to infinite dimensions and used it to achieve the usual state merging rates whenever the system to be transferred has finite entropy~\cite{Yamasaki2026decoupling}.

Quantum resource theories provide a framework for infinite-dimensional quantum information processing under restricted operations.
They describe resource distillation and formation~\cite{KuroiwaYamasaki2020}, relate resources to advantages in distinguishing physical processes~\cite{Regula2021,Lami2021}, and bound asymptotic conversion rates~\cite{KuroiwaYamasaki2021,Ferrari2023}.
In particular, entanglement illustrates the challenges specific to infinite dimensions.
Entropic entanglement measures can be discontinuous, although suitable energy restrictions restore continuity~\cite{Eisert2002,Shirokov2016}.
Separable states may require continuous mixtures of product states~\cite{HolevoShirokovWerner2005}, motivating extensions of entanglement measures to continuous decompositions~\cite{Shirokov2010convexroofs}.
Entanglement cannot be distilled from Gaussian states using Gaussian LOCC alone~\cite{EisertScheelPlenio2002,Fiurasek2002,GiedkeCirac2002}.
Recently, Yamasaki, Kuroiwa, Hayden, and Lami extended the usual LOCC entanglement-cost characterization to infinite-dimensional systems, assuming finite entropy for at least one local state~\cite{Yamasaki2025}.
However, as in the finite-dimensional case, this characterization treats classical communication as free.
This raises the following question:

\begin{center}
    \textbf{How does restricting communication affect the entanglement formation cost in infinite-dimensional systems?}
\end{center}

In this paper, we determine the formation cost when communication per copy must vanish in the many-copy limit.
Under the same entropy assumption, we show that the characterization in terms of entanglement of purification discussed above also holds in infinite dimensions.
The optimal rate can be approached using only classical messages, and allowing quantum messages at a vanishing rate does not lower it.

The proof consists of two parts: achievability and converse.
To establish achievability, we extend the Lo--Popescu dilution protocol~\cite{Lo1999} to infinite dimensions.
Its construction relies on counting arguments that assume a finite local dimension and thus does not directly apply when infinitely many local levels contribute.
We overcome this obstacle using a refined typicality argument that controls both the preparation error and the communication cost.
This yields a dilution protocol for pure states with finite local entropy that achieves the optimal entanglement rate, while both the preparation error and the amount of classical communication per copy vanish.
For the converse, we must rule out the possibility that accurate approximations to the target can be prepared at a substantially lower cost.
While Shirokov noted that entanglement of purification admits a continuity bound when both states satisfy the same energy constraint on one subsystem~\cite{Shirokov2025Approximation},
the output of an entanglement-formation protocol need not satisfy this constraint.
To overcome this obstacle, we establish one-sided asymptotic continuity of entanglement of purification.
Specifically, approximating many copies of the target with vanishing error cannot reduce the entanglement of purification by a nonvanishing amount per copy.
Together with the protocol, this establishes the operational meaning of entanglement of purification for infinite-dimensional state preparation when communication is a constrained resource.

These results shed new light on quantum entanglement in infinite-dimensional systems.
Our communication-efficient dilution protocol may help guide the development of entanglement manipulation schemes for physical systems with infinitely many levels.
Moreover, our continuity analysis of entanglement of purification provides tools that may also be useful for studying the continuity of other entropic quantities in infinite dimensions.
We expect these contributions to advance both the foundations of infinite-dimensional quantum information theory and the design of protocols that account for physical communication costs.

\section{Preliminary}

\subsection{Quantum information in infinite dimension}
In this section, we introduce our notation and review the mathematical background for infinite-dimensional quantum mechanics.
For details on the operator theory used below, see Ref.~\cite{Conway2000OperatorTheory}.

Throughout this paper, all Hilbert spaces are complex and separable. 
We use capital letters $A, B, \ldots $ to represent quantum systems, and we write the corresponding Hilbert spaces as $\mH_A, \mH_B, \ldots$. 
The Hilbert space of a joint quantum system $AB$ is $\mH_{AB} \coloneqq \mH_A \otimes \mH_B$. 
We let $\dim(A)\coloneqq\dim\mH_A$ denote the dimension of the system; we set $\dim(A) = \infty$ when the system is infinite-dimensional. 

A linear operator $B:\mH\to\mH$ is \textit{bounded} if the operator norm $\|B\|_\infty=\sup_{\|v\|=1}\|Bv\|$ is finite. 
The set of bounded operators is denoted by $\mB(\mH)$.
This set forms a Banach space with the operator norm. 
We let $I \in \mB(\mH)$ denote the identity operator on $\mH$, writing $I^A$ when specifying the system $A$. 
A bounded operator $P$ is \textit{positive semidefinite} if $\bra{v}P\ket{v} \geq 0$ for every $\ket{v} \in \mH$. 
If $P$ is positive semidefinite, we write $P \geq 0$. 
For a bounded positive semidefinite operator $P$ and an orthonormal basis $\{\ket{n}\}_n$ of $\mH$, the sum $\sum_n\bra{n}P\ket{n}\in[0,\infty]$ is independent of the choice of basis. 
We call $\Tr[P]\coloneqq\sum_n\bra{n}P\ket{n}$ the \textit{trace} of $P$, allowing the value $+\infty$.
A bounded operator $T$ is said to be \textit{trace-class} if the trace norm $\|T\|_1 \coloneqq \Tr[|T|] < \infty$, where $|T|\coloneqq\sqrt{T^\dagger T}$ and $\dagger$ represents the adjoint.
The set of trace-class operators is denoted by $\mT(\mH)$, which forms a Banach space with the trace norm. 
Note that the definition of the trace naturally extends to a (possibly non-positive) trace-class operator $T \in \mT(\mH)$ as $\Tr[T]\coloneqq\sum_n\bra{n}T\ket{n}$. 
This series is absolutely convergent and independent of the choice of basis.
For trace-class operators $T_1,T_2 \in \mT(\mH)$, we call $\frac{1}{2}\|T_1 - T_2\|_1$ the \textit{trace distance} between $T_1$ and $T_2$. 
The topology corresponding to the trace distance is called the \textit{trace-norm topology}. 
An \textit{isometry} $V^{A \to B}$ is a linear operator satisfying $(V^{A \to B})^\dagger V^{A \to B} = I^A$. 

A \textit{quantum state} is represented by a \textit{density operator}; that is, a positive semidefinite trace-class operator with trace $1$. 
The set of density operators on $\mH$ is denoted by $\mD(\mH)=\{\rho\in\mT(\mH):\rho\geq0,\ \Tr\rho=1\}$, which is a closed convex subset of $\mT(\mH)$ and is complete in the trace-norm metric. 
Unless specified otherwise, convergence and closedness for states are defined in terms of the trace-norm topology.
A state is \textit{pure} if it has rank one. 
We identify a unit vector $\ket{\psi}$ with the pure state $\psi\coloneqq\ketbra{\psi}{\psi}$ when no confusion arises.
We denote the closed support of $\rho$ by $\supp(\rho)\coloneqq(\ker\rho)^\perp$ and its orthogonal projector by $\Pi_\rho$. 
For a state $\rho^{AB}$ on the joint system $AB$, its reduced state on $A$ is denoted by $\rho^A=\Tr_B\rho^{AB}$. 
Here, the partial trace is characterized by
\begin{equation}
 \Tr[B\Tr_A T]=\Tr[(I^A\otimes B)T],\qquad B\in\mB(\mH_B),\ T\in\mT(\mH_{AB}).
\end{equation}
A purification of $\rho^A$ is a pure state $\psi^{AR}$ satisfying $\Tr_R\psi^{AR}=\rho^A$.
Every state admits a purification on a separable reference system. 

A \textit{quantum channel} $\mN^{A\to B}$ is a completely positive, trace-preserving bounded linear map $\mT(\mH_A)\to\mT(\mH_B)$. 
Its adjoint $\mN^*:\mB(\mH_B)\to\mB(\mH_A)$ is normal, completely positive, and unital. 
We denote the identity channel on $A$ by $\id^A$.
Channels on a subsystem are tensored with the identity channel on the other subsystems, whether or not that identity is displayed. 
Every channel admits a Stinespring isometry with a separable environment. 

The von Neumann entropy $S(\rho)$ of a state $\rho$ is defined by 
\begin{equation}
    S(\rho) \coloneqq \Tr[-\rho\log_2\rho]. 
\end{equation}
Here, $0\log_2 0\coloneqq0$, and the entropy may be $+\infty$.
When the state $\rho$ is on a system containing $A$, we also write
\begin{equation}
    S(A)_{\rho} \coloneqq S(\rho^A).
\end{equation}
The von Neumann entropy satisfies the following properties. 
\begin{enumerate}
    \item \textit{Additivity for product states.} 
    For $\rho^A \in \mathcal{D}(\mathcal{H}_A)$ and $\sigma^B \in \mathcal{D}(\mathcal{H}_B)$,
    \begin{equation}
        S(AB)_{\rho\otimes\sigma} = S(A)_{\rho} + S(B)_{\sigma}. 
    \end{equation}

    \item \textit{Subadditivity.} 
    For $\rho^{AB} \in \mathcal{D}(\mathcal{H}_{AB})$,  
    \begin{equation}
        S(AB)_{\rho} \leq S(A)_{\rho} + S(B)_{\rho}. 
    \end{equation}

    \item \textit{Araki–Lieb inequality.} 
    For $\rho^{AB} \in \mathcal{D}(\mathcal{H}_{AB})$,  
    \begin{equation}
        \begin{aligned}
        S(A)_\rho \leq S(AB)_\rho + S(B)_\rho,\\
        S(B)_\rho \leq S(AB)_\rho + S(A)_\rho.
        \end{aligned}
    \end{equation}

    \item \textit{Isometry invariance.} 
    For a state $\rho^{A} \in \mathcal D(\mathcal H^A)$ and an isometry $V^{A\to A^\prime}$, 
    \begin{equation}
        S(A^\prime)_{V \rho V^\dagger} = S(A)_{\rho}. 
    \end{equation}
\end{enumerate}

For a probability distribution $p$ on a finite or countable alphabet, its Shannon entropy is
\begin{equation}
    H(p)\coloneqq-\sum_xp(x)\log_2p(x),
\end{equation}
with the same convention at zero and allowing the value $+\infty$.
In particular, the binary entropy function $h_2:[0,1] \to [0,1]$ is defined by 
\begin{equation}
    h_2(p) \coloneqq H((p,1-p)) = -p\log_2p - (1-p)\log_2 (1-p)
\end{equation}
for $p \in [0,1]$. 

When $S(AB)_\rho$ and $S(B)_\rho$ are finite, the conditional quantum entropy is defined by
\begin{equation}
    S(A|B)_\rho\coloneqq S(AB)_\rho-S(B)_\rho.
\end{equation}
The conditional quantum entropy has the following continuity when $A$ is finite-dimensional. 
\begin{lemma}[Lemma~2 of Ref.~\cite{Winter2016}]
\label{lem:continuity_conditional_entropy}
Let $A$ and $B$ be quantum systems with $\dim(A) < \infty$ and let $\epsilon \in [0,1]$. 
For quantum states $\rho^{AB}, \sigma^{AB} \in \mathcal D(\mathcal H_{AB})$, 
if $\tfrac{1}{2}\|\rho^{AB} - \sigma^{AB} \|_1 \leq \epsilon$, we have 
\begin{equation}
    |S(A|B)_{\rho} - S(A|B)_{\sigma}| \leq 2\epsilon \log_2\dim(A) + g(\epsilon), 
\end{equation}
where $g:[0,\infty) \to [0,\infty)$ is continuous non-decreasing function defined by 
\begin{equation}
    \label{eq:def_g}
    g(t) \coloneqq (1+t)h_2\left(\frac{t}{1+t}\right) = (1+t)\log_2(1+t) - t\log_2t
\end{equation}
for $t \geq 0$. 
\end{lemma}

For positive semidefinite operators $P$ and $Q$, the fidelity $\fidelity(P,Q)$ is defined by 
    \begin{equation}
        \fidelity(P,Q)=\|\sqrt P\sqrt Q\|_1
        =\Tr\sqrt{\sqrt Q P\sqrt Q}.
    \end{equation}
For quantum states $\rho, \sigma \in \mathcal{D}(\mathcal{H})$, 
the purified distance $P(\rho,\sigma)$ is defined by 
\begin{equation}
    P(\rho,\sigma) \coloneqq \sqrt{1 - \fidelity(\rho,\sigma)^2}, 
\end{equation}
The Fuchs--van de Graaf inequality implies~\cite{WildeQi2018,Berta2016}
\begin{equation}
    P(\rho,\sigma)^2 \leq \|\rho - \sigma\|_1 \leq 2P(\rho,\sigma). 
\end{equation}

We use Landau notation for the limit $n\to\infty$.
For a real sequence $(f_n)_n$ and a positive sequence $(g_n)_n$,
we write $f_n = O(g_n)$ if there exists a constant $C > 0$ such that
$|f_n| \leq Cg_n$ for all sufficiently large $n$,
and $f_n = o(g_n)$ if $\lim_{n \to \infty} f_n/g_n = 0$.

\subsection{Entanglement of purification}
We define the entanglement of purification~\cite{Terhal2002}. 

\begin{definition}[Entanglement of purification]
    \label{def:entanglement_of_purification} 
    The entanglement of purification $E_p(\rho^{AB})$ of a quantum state $\rho^{AB} \in \mathcal{D}(\mathcal{H}_A \otimes \mathcal{H}_B)$ is defined by 
    \begin{equation}
        \label{eq:purification}
        E_p(\rho^{AB}) \coloneqq \inf\left\{S(AA^\prime)_{\psi} : \ket{\psi}^{ABA^\prime B^\prime} \in \mathcal{H}_{A}\otimes \mathcal{H}_{B} \otimes \mathcal{H}_{A^\prime}\otimes \mathcal{H}_{B^\prime}, \,\, \Tr_{A^\prime B^\prime} \left[\ketbra{\psi}{\psi}^{ABA^\prime B^\prime} \right] = \rho^{AB}\right\}, 
    \end{equation}
    where $S$ is the von Neumann entropy, and the infimum is over arbitrary separable auxiliary systems $A^\prime$ and $B^\prime$. 
\end{definition} 
There is another expression of $E_p$, which is immediately obtained from the definition. 
\begin{lemma}[Alternative expression]
    \label{lem:ep_extensions}
        \begin{equation}
        E_p(\rho^{AB}) = \inf\left\{S(AE)_{\omega} : \omega^{ABE} \in \mathcal{D}(\mathcal{H}_{A}\otimes \mathcal{H}_{B} \otimes \mathcal{H}_{E}), \,\, \Tr_{E} \left[\omega^{ABE} \right] = \rho^{AB}\right\}. 
    \end{equation}
    The infimum is over arbitrary separable auxiliary systems $E$.
\end{lemma}

\begin{proof}
    First, let $\psi^{ABA^\prime B^\prime}$ be an arbitrary purification of $\rho^{AB}$. 
    From this purification, define an extension 
    \begin{equation}
        \omega^{ABA^\prime}\coloneqq\Tr_{B^\prime}\psi^{ABA^\prime B^\prime}  
    \end{equation} 
    of $\rho^{AB}$. 
    Then, by construction, $\psi^{ABA^\prime B^\prime}$ and $\omega^{ABA^\prime}$ have the same value of $S(AA^\prime)$.
    Therefore, we have 
    \begin{equation}
        E_p(\rho^{AB}) \geq \inf\left\{S(AE)_{\omega} : \omega^{ABE} \in \mathcal{D}(\mathcal{H}_{A}\otimes \mathcal{H}_{B} \otimes \mathcal{H}_{E}), \,\, \Tr_{E} \left[\omega^{ABE} \right] = \rho^{AB}\right\}, 
    \end{equation}
    where we relabel as $E = A^\prime$. 
    Conversely, let $\omega^{ABE}$ be an arbitrary extension of $\rho^{AB}$. 
    Then, there exists a purification $\psi^{ABEF}$ on a separable auxiliary system $F$.
    By construction, $\omega^{ABE}$ and $\psi^{ABEF}$ have the same value of $S(AE)$.
    Therefore, we have 
    \begin{equation}
        E_p(\rho^{AB}) \leq \inf\left\{S(AE)_{\omega} : \omega^{ABE} \in \mathcal{D}(\mathcal{H}_{A}\otimes \mathcal{H}_{B} \otimes \mathcal{H}_{E}), \,\, \Tr_{E} \left[\omega^{ABE} \right] = \rho^{AB}\right\}, 
    \end{equation}
    where we relabel as $A^\prime = E$ and $B^\prime = F$, 
    which completes the proof. 
\end{proof}

\begin{lemma}[Subadditivity]
    \label{lem:ep_subadditivity}
    For bipartite states $\rho^{A_1B_1}$ and $\sigma^{A_2B_2}$, with the product state viewed across the bipartition $A_1A_2:B_1B_2$,
    \begin{equation}
        E_p(\rho^{A_1B_1}\otimes\sigma^{A_2B_2})
        \leq E_p(\rho^{A_1B_1})+E_p(\sigma^{A_2B_2}).
    \end{equation}
\end{lemma}

\begin{proof}
    If either term on the right-hand side is infinite, the inequality is immediate.
    Hence, let us assume $E_p(\rho^{A_1B_1}) < \infty$ and $E_p(\sigma^{A_2B_2}) < \infty$. 
    Fix $\epsilon>0$. 
    Choose purifications $\psi^{A_1B_1A_1^\prime B_1^\prime}$ of $\rho^{A_1B_1}$ and $\varphi^{A_2B_2A_2^\prime B_2^\prime}$ of $\sigma^{A_2B_2}$ such that 
    \begin{align}
        S(A_1A_1^\prime)_{\psi} &\leq E_p(\rho^{A_1B_1}) + \frac{\epsilon}{2}, \\ 
        S(A_2A_2^\prime)_{\varphi} &\leq E_p(\rho^{A_2B_2}) + \frac{\epsilon}{2}. 
    \end{align}
    Since $\psi^{A_1B_1A_1^\prime B_1^\prime} \otimes \varphi^{A_2B_2A_2^\prime B_2^\prime}$ is a purification of $\rho^{A_1B_1}\otimes\sigma^{A_2B_2}$, we have 
    \begin{equation}
        E_p(\rho\otimes\sigma) \leq S(A_1A_2A_1^\prime A_2^\prime)_{\psi \otimes \varphi} = S(A_1A_1^\prime)_\psi+S(A_2A_2^\prime)_\varphi,
    \end{equation}
    where we used the additivity of the von Neumann entropy. 
    Thus, by these inequalities, 
    \begin{equation}
        E_p(\rho\otimes\sigma)
        \leq E_p(\rho)+E_p(\sigma)+\epsilon. 
    \end{equation}
    Since we can take an arbitrarily small $\epsilon > 0$, this proves the claim.
\end{proof}

Assigning the entire purifying system to either party gives
\begin{equation}
    0\leq E_p(\rho^{AB})\leq\min\{S(A)_\rho,S(B)_\rho\}.
\end{equation}
Thus, when $\min\{S(A)_\rho,S(B)_\rho\}<\infty$, Lemma~\ref{lem:ep_subadditivity} shows that $\{E_p(\rho^{\otimes n})\}_{n\geq1}$ is a subadditive sequence satisfying
\begin{equation}
    0\leq E_p(\rho^{\otimes n})\leq n\min\{S(A)_\rho,S(B)_\rho\}<\infty.
\end{equation}
Fekete's lemma~\cite{Fekete1923} therefore ensures that the following limit exists:
\begin{equation}
    E_p^\infty(\rho^{AB})
    \coloneqq\lim_{n\to\infty}\frac{1}{n}E_p(\rho^{\otimes n})
    =\inf_{k\geq1}\frac{1}{k}E_p(\rho^{\otimes k}).
\end{equation}

\subsection{Entanglement dilution with local operations and negligible communication}
We define a class of operations that can be implemented by local operations and negligible communication. 

\begin{definition}
    \label{def:lo_m}
    A quantum channel $\mathcal{N}^{A_1B_1 \to A_2B_2}$ is said to be in $\lo(m)$ if $\mathcal{N}^{A_1B_1 \to A_2B_2}$ consists of local operations and communication up to $m$ bits+qubits in total. 
    The budget is a worst-case total over both directions, and local ancillas are independent, with no free shared randomness or additional shared entanglement.
\end{definition}

We define the entanglement cost under local operations and negligible communication. 

\begin{definition}
    \label{def:EC_lo_nglg}
    For a quantum state $\rho^{AB} \in \mathcal{D}(\mathcal{H}_A \otimes \mathcal{H}_B)$, the entanglement cost under local operations and negligible communication $E_{C,\mathrm{LO+ng\text{-}com}}(\rho^{AB})$ of $\rho^{AB}$ is defined by 
    \begin{equation}
        \begin{aligned}
        E_{C,\mathrm{LO+ng\text{-}com}}(\rho^{AB}) \coloneqq \inf \Bigl\{r \geq 0:\;& \exists (m_n,\mathcal{E}_n)_{n\geq1},\quad m_n=o(n),\quad \mathcal{E}_n\in\lo(m_n),\\
        &\lim_{n \to \infty}\left\|\mathcal{E}_n\left(\Phi_2^{\otimes \lfloor rn \rfloor}\right)-\rho^{\otimes n}\right\|_1=0\Bigr\},
        \end{aligned}
    \end{equation}
    where 
    \begin{equation}
        \Phi_2 \coloneqq \ketbra{\Phi_2}{\Phi_2}
    \end{equation}
    with 
    \begin{equation}
        \ket{\Phi_2} \coloneqq \frac{\ket{00} + \ket{11}}{\sqrt{2}}
    \end{equation}
    is the ebit. 
\end{definition}

\section{Main results and our contribution}
The main theorem of this paper is the characterization of $E_{C,\mathrm{LO+ng\text{-}com}}$ using $E_p$ in infinite dimension.  
\par\medskip
\begingroup
\setlength{\fboxsep}{8pt}
\setlength{\fboxrule}{0.7pt}
\noindent\fcolorbox{blue!60!black}{blue!3}{%
\begin{minipage}{\dimexpr\linewidth-2\fboxsep-2\fboxrule\relax}
\begin{theorem}
    \label{thm:main_theorem}
    Let $\rho^{AB} \in \mathcal{D}(\mathcal{H}_A \otimes \mathcal{H}_B)$ be a bipartite quantum state with 
    \begin{equation}
        \min\{S(A)_{\rho},S(B)_{\rho}\} < \infty. 
    \end{equation}
    Then, 
    \begin{equation}
        E_{C,\mathrm{LO+ng\text{-}com}}(\rho^{AB}) = E_p^\infty(\rho^{AB}).
    \end{equation}
\end{theorem}
\end{minipage}%
}
\par
\endgroup
\medskip

\vspace{5mm}

Our proof consists of achievability and converse, both of which require additional arguments in infinite dimensions.
For achievability, in Sec.~\ref{sec:achievability}, we extend the Lo--Popescu dilution protocol~\cite{Lo1999}.
Its finite-dimensional counting arguments do not directly apply when the Schmidt decomposition contains infinitely many terms.
The weak-typicality construction used in Ref.~\cite{Yamasaki2025} achieves the optimal entanglement rate by teleporting the retained subsystem, but does not ensure vanishing communication per copy.
We therefore use a refined version of weak typicality in which the tolerance decreases with the number of copies while the typical probability still approaches one (Lemma~\ref{lem:refined_weak_typicality}).
Combining this refinement with a grouping of nearby Schmidt probabilities allows us to prepare most of the entanglement directly from Bell pairs.
Only the remaining part requires communication.
This gives the infinite-dimensional dilution protocol in Theorem~\ref{thm:direct_part_pure}, which achieves the optimal entanglement rate with vanishing classical communication per copy.

For the converse, in Sec.~\ref{sec:converse}, we combine monotonicity under local operations and a bound on the increase of $E_p$ under communication (Corollary~\ref{cor:loq_monotonicity}) with one-sided asymptotic continuity.
The latter must ensure that approximating many copies of the target cannot substantially lower $E_p$ per copy.
Finite-dimensional continuity estimates depend on dimension and therefore do not apply directly.
Moreover, an arbitrary preparation protocol need not satisfy an energy constraint, even when its output is close to a target with finite energy.
The one-sided continuity argument for entanglement of formation used in Ref.~\cite{Yamasaki2025}, based on Ref.~\cite{Shirokov2023}, does not directly give the corresponding statement for $E_p$.
The difficulty is that $E_p$ involves an optimization over auxiliary quantum systems: an energy bound on the target's local state alone does not control the entropy on the enlarged system.

We overcome this difficulty in two steps.
First, weak typicality gives a local compression channel whose output has finite-dimensional support and which approximately preserves the target (Lemma~\ref{lem:weak_typical_compression}).
Applying this channel to an approximate output preserves its convergence to the target and cannot increase $E_p$.
Second, when one local marginal has finite rank, we show that the infimum defining $E_p$ can be approached using finite-dimensional auxiliary systems in the extension formula of Lemma~\ref{lem:ep_extensions} (Lemma~\ref{lem:finite-dim_environment_approximation}).
This approximation preserves the bipartite state exactly and controls both the auxiliary dimension and the increase in the entropy being minimized.

The finite auxiliary dimension then allows us to apply the known one-sided entropy continuity bound.
We choose a Hamiltonian satisfying the Gibbs hypothesis for which the target's local state has finite energy, and extend it by the identity on the auxiliary system.
The extended Hamiltonian still satisfies the Gibbs hypothesis because the auxiliary system is finite-dimensional.
A suitable extension of the target therefore has controlled energy, while no energy constraint is needed on the approximate output.
By balancing the auxiliary approximation against the distance between the states, the resulting entropy correction vanishes per copy.
This establishes the one-sided asymptotic continuity in Theorem~\ref{thm:one-side asymptotic continuity} and completes the converse.

\section{Achievability}
\label{sec:achievability}
In this section, we show the achievability of Theorem~\ref{thm:main_theorem}. 
\begin{theorem}
    \label{thm:direct_part}
    Let $\rho^{AB} \in \mathcal{D}(\mathcal{H}_A \otimes \mathcal{H}_B)$ be a bipartite quantum state with $\min\{S(A)_{\rho},S(B)_{\rho}\} < \infty$. 
    Then, 
    \begin{equation}
    \label{eq:direct_part}
    E_{C,\mathrm{LO+ng\text{-}com}}(\rho^{AB}) \leq E_p^\infty(\rho^{AB}). 
\end{equation}
\end{theorem}

To show the achievability, we need a refined version of the weak typicality shown in the following lemma. 
\begin{lemma}[Refined weak typicality]
    \label{lem:refined_weak_typicality}
    Let $p = (p(x))_{x \in \mathcal{X}}$ be a probability distribution on a finite or countably infinite set $\mathcal{X}$ with $H(p) < \infty$.  
    Then, there exists a sequence $\{\delta_n > 0\}_n$ with $\delta_n \to 0$ such that 
    \begin{equation}
        \label{eq:refined_weak_typicality_1}
        p^{\otimes n}(T_n) \to 1
    \end{equation}
    where 
    \begin{equation}
        \label{eq:def_T_n}
        T_n \coloneqq \left\{x^n \in \mathcal{X}^n : 2^{-n(H(p)+\delta_n)} \leq p^{\otimes n}(x^n) \leq 2^{-n(H(p)-\delta_n)} \right\}. 
    \end{equation}
    Moreover, 
    \begin{equation}
    \label{eq:refined_weak_typicality_2}
        |T_n| \leq 2^{n(H(p) + \delta_n)}. 
    \end{equation}
\end{lemma}

\begin{proof}
    For $i = 1,2,\ldots,n$, define independent random variables $X_i \sim p$. 
    Define 
    \begin{equation}
        D_n \coloneqq \left|\frac{1}{n} \sum_{i = 1}^n -\log_2p_{X_i} - H(p)\right|. 
    \end{equation}
    By the weak law of large numbers, for any $\epsilon > 0$ and $\eta > 0$, there exists a positive integer $N$ such that for all $n \geq N$ 
    \begin{equation}
        \mathrm{Pr}\{D_n > \epsilon\} < \eta.
    \end{equation}
    Hence, for each positive integer $j$, we can choose a strictly increasing sequence $\{N_j\}_j$ of positive integers such that 
    \begin{equation}
        \label{eq:weak_law}
        \tilde{n} \geq N_j \Rightarrow \mathrm{Pr}\left\{D_{\tilde{n}} > \frac{1}{j}\right\} < \frac{1}{j}. 
    \end{equation}
    For $n < N_1$, set $\delta_n \coloneqq 1$.
    Now, for each $n\geq N_1$, define $\delta_n$ by  
    \begin{equation}
        \delta_n \coloneqq \frac{1}{j} \quad (N_j \leq n < N_{j+1}). 
    \end{equation}
    This is a nonincreasing sequence with $\delta_n \to 0$ as $n\to \infty$. 
    
    Let $n$ be a positive integer such that $N_j \leq n < N_{j+1}$. 
    With this definition of $\delta_n$, using Eq.~\eqref{eq:weak_law}, 
    we have 
    \begin{equation}
        p^{\otimes n}(T_n) = \mathrm{\Pr}\left\{x^n \in T_n \right\} = \mathrm{\Pr}\left\{D_n \leq \delta_n \right\} \geq 1 - \delta_n \to 1, 
    \end{equation}
    which proves Eq.~\eqref{eq:refined_weak_typicality_1}. 

    In addition, due to the definition of $T_n$, 
    \begin{equation}
        p^{\otimes n}(T_n) \geq 2^{-n(H(p) + \delta_n)} |T_n|. 
    \end{equation}
    Since $p^{\otimes n}(T_n) \leq 1$, we have 
    \begin{equation}
        |T_n| \leq 2^{n(H(p) + \delta_n)}, 
    \end{equation}
    which proves Eq.~\eqref{eq:refined_weak_typicality_2}. 
\end{proof}

Next, we construct an entanglement dilution protocol for pure states, which is implemented by local operations and negligible communication. 
This is an infinite-dimensional version of the entanglement dilution protocol by Lo and Popescu~\cite{Lo1999}. 
\begin{theorem}[Infinite-dimensional Lo–Popescu protocol]
    \label{thm:direct_part_pure}
    Let $\ket{\psi}^{AB}$ be a bipartite pure state with $S\coloneqq S(A)_{\psi} = S(B)_{\psi} < \infty$. 
    Fix $\epsilon > 0$. 
    Then, for all sufficiently large $n$, there exists a dilution protocol to generate a pure state $\ket{\psi_n^\prime}$ with 
    \begin{equation}
        \|\psi_n^\prime - \psi^{\otimes n}\|_1 \leq \epsilon
    \end{equation}
    from $nS + o(n)$ ebits that only uses local operations and $o(n)$ qubit- or bit-communication. 
\end{theorem}
\begin{proof}
    Let 
    \begin{equation}
        \ket{\psi}^{AB} \coloneqq \sum_{x} \sqrt{p(x)}\ket{x}^A\ket{x}^B 
    \end{equation}
    be the Schmidt decomposition of $\ket{\psi}^{AB}$. 
    It holds that $H(p) = S < \infty$. 
    
    If $S = 0$, the state $\ket{\psi}^{AB}$ is a product state, and thus $\ket{\psi}^{AB}$ can be generated by local operations without consuming any entanglement. 
    In the following, we assume that $S > 0$. 

    Define $\{\delta_n\}_n \to 0$ and $T_n$ as shown in Lemma~\ref{lem:refined_weak_typicality}.
    We consider sufficiently large $n$ throughout the following construction. 
    Recall that 
    \begin{equation}
        T_n \coloneqq \left\{x^n \in \mathcal{X}^n : 2^{-n(S+\delta_n)} \leq p^{\otimes n}(x^n) \leq 2^{-n(S-\delta_n)} \right\}. 
    \end{equation}
    Our protocol consists of the following steps. 
    \begin{enumerate}
        \item Construct an approximation $\ket{\psi_n^\prime}$ of the target state $\ket{\psi}^{\otimes n}$:
        \begin{enumerate}
            \item Divide the typical set $T_n$ into several bins $T_n^{(l)}$. 
            \item Construct an approximation $\ket{\tilde{\psi}_n}$ of the target state so that the Schmidt coefficients are all the same on each bin $T_n^{(l)}$. 
            \item Truncate $T_n^{(l)}$ so that every resulting bin $T_n^{(l)\prime}$ consists of several common blocks of the same size.  
            \item Construct an approximation $\ket
            {\psi_n^\prime}$ of $\ket{\tilde{\psi}_n}$ based on the truncated bins $T_n^{(l)\prime}$. 
        \end{enumerate} 
        \item Exactly generate the approximate state $\ket{\psi_n^\prime}$ using the structure of the truncated bins. 
    \end{enumerate}
    
    \textit{Step 1-a: Divide $T_n$ into multiplicative bins.}
    We divide the set $T_n$ into several bins. Set $\gamma_n \coloneqq1/n$. 
    For $l = 0,1,2,\ldots$, define a bin
    \begin{equation}
        T_{n}^{(l)} \coloneqq \left\{x^n \in T_n : b_{n,l} \leq p^{\otimes n}(x^n) < b_{n,l+1} \right\}, 
    \end{equation}
    where 
    \begin{equation}
        b_{n,l} \coloneqq 2^{-n(S+\delta_n)}(1+\gamma_n)^l. 
    \end{equation}
    Since the equation 
    \begin{equation}
        b_{n,l+1} = 2^{-n(S - \delta_n)}
    \end{equation}
    holds when 
    \begin{equation}
        l + 1 = \frac{2n\delta_n}{\log_2(1+\gamma_n)}, 
    \end{equation}
    there are 
    \begin{equation}
        L_n \coloneqq \left\lfloor \frac{2n\delta_n}{\log_2(1+\gamma_n)} \right\rfloor + 1 \leq \frac{2n\delta_n}{\log_2(1+\gamma_n)} + 1
    \end{equation}
    meaningful bins. By definition, $L_n = O(n^2)$ since 
    $\log_2(1 + \gamma_n) = \log_2\left(1 + 1/n\right) \leq 2/n$. 
    By construction, $\{T_n^{(l)}: l = 0,1,\ldots,L_n-1\}$ forms a family of disjoint sets with
    \begin{equation}
        T_n = \bigsqcup_{l=0}^{L_n-1} T_n^{(l)}. 
    \end{equation}
    
    \textit{Step 1-b: Approximate the product distribution $p^{\otimes n}$ so that the distribution on $T_n^{(l)}$ is uniform.}
    Define an unnormalized probability distribution $q_n = (q_n({x^n}))_{x^n \in T_n}$ by 
    \begin{equation}
        q_n(x^n) \coloneqq b_{n,l}
    \end{equation}
    for $x^n \in T_{n}^{(l)}$. 
    By definition, we have 
    \begin{equation}
        \label{eq:relation_q_and_p}
        \frac{p^{\otimes n}(x^n)}{1+\gamma_n} \leq q_n(x^n) \leq p^{\otimes n}(x^n)
    \end{equation}
    for all $x^n \in T_n$. 
    Thus, $q_n$ is an endpoint approximation of $p^{\otimes n}$. 
    Note that $q_n$ is uniform on $T_{n}^{(l)}$ for all $l$. 
    Now, with $q_n$, construct a pure state $\ket{\tilde{\psi}_n}$ by  
    \begin{equation}
        \ket{\tilde{\psi}_n}^{A^nB^n} \coloneqq \frac{1}{\sqrt{Z_n}} \sum_{x^n \in T_n} \sqrt{q_n(x^n)} \ket{x^n}^{A^n}\ket{x^n}^{B^n}, 
    \end{equation}
    where 
    \begin{equation}
        Z_n \coloneqq \sum_{x^n \in T_n} q_n(x^n). 
    \end{equation}
    Due to Eq.~\eqref{eq:relation_q_and_p} and $Z_n\leq p^{\otimes n}(T_n)$, it holds that 
    \begin{equation}
        \braket{\psi^{\otimes n}}{\tilde{\psi}_n} =  \frac{\sum_{x^n \in T_n}\sqrt{p^{\otimes n}(x^n)q_n(x^n)}}{\sqrt{Z_n}} \geq \frac{\sum_{x^n \in T_n} p^{\otimes n}(x^n)}{\sqrt{Z_n(1+\gamma_n)}} \geq \sqrt{\frac{p^{\otimes n}(T_n)}{1+\gamma_n}}. 
    \end{equation}
    
    \textit{Step 1-c: Truncate $T_n^{(l)}$.}
    Set
    \begin{align}
        s_n &\coloneqq \lceil \sqrt{n} + \log_2 L_n \rceil\\ 
        d_n &\coloneqq 2^{\lfloor n(S-\delta_n)\rfloor - s_n}. 
    \end{align}
    Since $\log_2 L_n = o(n)$, $d_n \geq 1$ for all sufficiently large $n$. 
    We aim to adjust the size of each bin so that every bin consists of several blocks of size $d_n$. 
    For this purpose, we discard a small fraction of sequences from every bin to adjust its size. 
    More specifically, for each bin $T_n^{(l)}$, define a new truncated bin $T_n^{(l)\prime}$ by only retaining 
    \begin{equation}
        d_n\left\lfloor\frac{|T_n^{(l)}|}{d_n}\right\rfloor \eqqcolon d_n N_{n,l}
    \end{equation}
    sequences from $T_n^{(l)}$. 
    Thus, every truncated bin $T_n^{(l)\prime}$ consists of $N_{n,l}$ blocks of size $d_n$ as desired. 
    
    \textit{Step 1-d: Construct an approximation of $\ket{\psi}^{\otimes n}$ based on the truncated bins.}
    Define the truncated weak typical set $T_n^\prime$ by 
    \begin{equation}
        T_n^\prime \coloneqq \bigsqcup_{l=0}^{L_n-1} T_n^{(l)\prime}, 
    \end{equation}
    and also define a pure state 
    \begin{equation}
        \ket{\psi^{\prime}_n}^{A^nB^n} \coloneqq \frac{1}{\sqrt{W_n}} \sum_{x^n \in T_n^\prime} \sqrt{q_n(x^n)} \ket{x^n}^{A^n}\ket{x^n}^{B^n}, 
    \end{equation}
    where 
    \begin{equation}
        W_n \coloneqq \sum_{x^n \in T_n^\prime} q_n(x^n). 
    \end{equation}
    This normalization factor $W_n$ is bounded below by 
    \begin{equation}
        W_n = Z_n - \sum_{x^n \in T_n\setminus T_n^\prime} q_n(x^n) \geq Z_n - L_nd_n2^{-n(S - \delta_n)} \geq Z_n - 2^{-\sqrt{n}}. 
    \end{equation}
    Since $Z_n\to1$ and $W_n\to1$, both normalizations are positive for all sufficiently large $n$.
    This state $\ket{\psi^{\prime}_n}$ serves as a good approximation of $\ket{\psi}^{\otimes n}$. 
    Indeed, we have 
    \begin{equation}
        \braket{\tilde{\psi}_n}{\psi_n^\prime} =  \frac{\sum_{x^n \in T_n^\prime}q_n(x^n)}{\sqrt{W_nZ_n}} = \sqrt{\frac{W_n}{Z_n}} \geq \sqrt{1 - \frac{2^{-\sqrt{n}}}{Z_n}} \geq \sqrt{1 - \frac{2^{-\sqrt{n}}(1+\gamma_n)}{p^{\otimes n}(T_n)}}. 
    \end{equation}
    Therefore, it holds that 
    \begin{equation}
        \left\|\psi^{\otimes n} - \psi_{n}^{\prime}\right\|_1 \leq \left\|\psi^{\otimes n} - \tilde{\psi}_{n}\right\|_1 + \left\|\tilde{\psi}_n - \psi_{n}^{\prime}\right\|_1 \leq 2\sqrt{1 - \frac{p^{\otimes n}(T_n)}{1+\gamma_n}} + 2\sqrt{\frac{2^{-\sqrt{n}}(1+\gamma_n)}{p^{\otimes n}(T_n)}} \to 0. 
    \end{equation}
    Thus, for all sufficiently large $n$, we have 
    \begin{equation}
        \left\|\psi^{\otimes n} - \psi_{n}^{\prime}\right\|_1 \leq \epsilon.
    \end{equation}
    
    \textit{Step 2: Exactly generate $\ket{\psi_n^\prime}$.}
    Finally, we show a protocol to exactly generate $\psi^\prime_n$ for sufficiently large $n$, which completes the proof of the direct part. 
    
    Observe that each sequence $x^n \in T_n^\prime$ can be characterized by the following three parameters: (i) $0\leq l \leq L_n-1$, which specifies in which bin $T_n^{(l)\prime}$ the sequence $x^n$ resides; (ii) $1\leq t \leq N_{n,l}$, which specifies which ($d_n$-dimensional) block $x^n$ belongs to; (iii) $1\leq r \leq d_n$, which is the label in the $d_n$-dimensional block.  
    Then, up to local isometries, the state $\ket{\psi_n^\prime}$ can be written as 
    \begin{align}
        \ket{\psi_n^\prime} 
        &= \frac{1}{\sqrt{W_n}}\sum_{l = 0}^{L_n-1} \sum_{t = 1}^{N_{n,l}}\sum_{r = 1}^{d_n}\sqrt{b_{n,l}} \ket{l,t,r}^{A^n}\ket{l,t,r}^{B^n}\\
        &= \left(\sum_{l = 0}^{L_n-1} \sum_{t = 1}^{N_{n,l}} \sqrt{\frac{d_n b_{n,l}}{W_n}} \ket{l,t}\ket{l,t}\right) \otimes \left(\frac{1}{\sqrt{d_n}}\sum_{r=1}^{d_n}\ket{r}\ket{r}\right)\\
        & \eqqcolon \ket{\Delta_n} \otimes \ket{\Phi_{d_n}}. 
    \end{align}
    
    Now, we show a protocol to exactly generate $\ket{\psi_n^\prime}$. 
    In the protocol, Alice and Bob generate $\ket{\Phi_{d_n}}$ and $\ket{\Delta_n}$ separately.
    \begin{enumerate}
        \item The state $\ket{\Phi_{d_n}}$ is a $d_n$-dimensional maximally entangled state. 
        Thus, Alice and Bob directly use $\log_2 d_n = nS + o(n)$ ebits as $\ket{\Phi_{d_n}}$.
        This part does not use any communication between Alice and Bob. 
        \item For the other state $\ket{\Delta_n}$, Alice first generates this state locally, and then sends Bob's half via qubit communication. 
        The total amount $Q_n$ of qubit communication needed in this stage is 
            \begin{equation}
                \begin{aligned}
                Q_n &= \left\lceil\log_2\left(\sum_{l = 0}^{L_n-1} N_{n,l}\right)\right\rceil
                = \left\lceil\log_2 \left(\sum_{l=0}^{L_n-1}\left\lfloor\frac{|T_n^{(l)}|}{d_n}\right\rfloor\right)\right\rceil\\
                &\leq \left\lceil\log_2\left(\sum_{l=0}^{L_n-1} \frac{|T_n^{(l)}|}{d_n}\right)\right\rceil
                =\left\lceil\log_2 \left(\frac{|T_n|}{d_n}\right)\right\rceil
                \leq 2n\delta_n + s_n+ 2 = o(n).
                \end{aligned}
            \end{equation}
    \end{enumerate} 
    Therefore, overall, the above protocol only uses local operations and negligible communication, and consumes $nS + o(n)$ ebits. 
    
    Note that if only classical communication between Alice and Bob is allowed, to generate $\ket{\Delta_n}$, they perform quantum teleportation instead. 
    The additional ebit cost for the teleportation is $Q_n = o(n)$, and the classical communication cost is $2Q_n = o(n)$. 
\end{proof}

\begin{remark}[Dilution from infinite-dimensional decoupling]
    \label{rem:yamasaki_dilution}
    The asymptotic entanglement and communication rates in Theorem~\ref{thm:direct_part_pure} also follow from Yamasaki's decoupling theorem~\cite[Theorem~17]{Yamasaki2026decoupling} by taking a one-dimensional reference system and applying Uhlmann's theorem.
    In this case, the resulting approximating states may be mixed.
    A detailed derivation is given in Appendix~\ref{app:yamasaki_dilution}.
\end{remark}

\begin{proof}[Proof of Theorem~\ref{thm:direct_part}]
    Fix a positive number $\epsilon > 0$ and a positive integer $k \geq 1$. 
    Let $\ket{\psi_k}^{A^kE_k B^kF_k}$ be a purification of $\rho^{\otimes k}$ such that 
    \begin{equation}
        S(A^kE_k)_{\psi_k} \leq E_p(\rho^{\otimes k}) + \epsilon. 
    \end{equation}
    Fix a positive number $\epsilon^{\prime} > 0$. 
    By Theorem~\ref{thm:direct_part_pure}, for all sufficiently large $m$, we can generate a pure state that is $\epsilon^\prime$-close to $\ket{\psi_k}^{\otimes m}$ by consuming $m S(A^kE_k)_{\psi_k} + o(m) \leq m(E_p(\rho^{\otimes k}) + \epsilon) + o(m)$ ebits. 
    The construction in its proof gives a single sequence whose trace-distance error tends to zero and whose communication cost is $o(m)$.
    By tracing out the system $(E_kF_k)^{\otimes m}$, we have a state $\epsilon^\prime$-close to $\rho^{\otimes km}$. 

    To have a protocol that works for every sufficiently large $n$, set $m = \lceil n/k\rceil$ in the above discussion. 
    Then, for all sufficiently large $n$, we can generate a state $\epsilon^\prime$-close to $\rho^{\otimes k\lceil n/k\rceil}$ by consuming up to $m(E_p(\rho^{\otimes k}) + \epsilon) + o(m)$ ebits. 
    By discarding $k\lceil n/k\rceil - n (\leq k)$ systems, we have a state $\epsilon^\prime$-close to $\rho^{\otimes n}$ at the end. 
    Now, the ebit rate of this task is upper-bounded by 
    \begin{equation}
        \frac{m(E_p(\rho^{\otimes k}) + \epsilon) + o(m)}{n} \leq \left(1 + \frac{k}{n}\right)\frac{E_p(\rho^{\otimes k}) + \epsilon}{k} + \frac{o(n)}{n} \to \frac{E_p(\rho^{\otimes k}) + \epsilon}{k}\,\,(n \to \infty). 
    \end{equation}
    Every rate $r>(E_p(\rho^{\otimes k})+\epsilon)/k$ supplies enough ebits for this sequence for all sufficiently large $n$; surplus ebits are discarded locally.
    Therefore, since we can take arbitrarily small $\epsilon$ and the error tends to zero, we have 
    \begin{equation}
        E_{C,\mathrm{LO+ng\text{-}com}}(\rho) \leq \frac{E_p(\rho^{\otimes k})}{k}
    \end{equation}
    for any positive integer $k$. Hence, 
    \begin{equation}
        E_{C,\mathrm{LO+ng\text{-}com}}(\rho) \leq E_p^\infty(\rho). 
    \end{equation}
\end{proof}

\section{Converse}
\label{sec:converse}
In this section, we show the converse of Theorem~\ref{thm:main_theorem}. 

\begin{theorem}
    \label{thm:converse}
    Let $\rho^{AB} \in \mathcal{D}(\mathcal{H}_A \otimes \mathcal{H}_B)$ be a bipartite quantum state with $\min\{S(A)_{\rho},S(B)_{\rho}\} < \infty$.
    Then, 
    \begin{equation}
        \label{eq:converse}
        E_{C,\mathrm{LO+ng\text{-}com}}(\rho^{AB}) \geq E_p^\infty(\rho^{AB}). 
    \end{equation}
\end{theorem}

\subsection{Monotonicity of entanglement of purification}
Here, we discuss how the value of $E_p$ varies by applying local operations and communication. 
First, we show the monotonicity of $E_p$ under local operations. 
\begin{lemma}
    \label{lem:local_monotonicity}
    Let $\rho^{AB}$ be a bipartite state and $\mathcal{M}^{A\to A^\prime}$ be a local quantum channel on system $A$. 
    Then, it holds that 
    \begin{equation}
        E_p((\mathcal{M}^{A\to A^\prime}\otimes \id^B)(\rho^{AB})) \leq E_p(\rho^{AB}). 
    \end{equation}
\end{lemma}
\begin{proof}
    Fix $\mu > 0$, and pick an extension $\omega^{ABE}$ of $\rho^{AB}$ such that 
    \begin{equation}
        S(AE)_{\omega} \leq E_p(\rho) + \mu. 
    \end{equation}
    Let $V^{A\to A^\prime F}$ be a Stinespring dilation of $\mathcal{M}^{A\to A^\prime}$. 
    Due to the isometry invariance of the von Neumann entropy, we have 
    \begin{equation}
        S(A^{\prime} FE)_{V\omega V^\dagger} = S(AE)_{\omega}. 
    \end{equation}
    Since $V\omega V^\dagger$ is an extension of $(\mathcal{M}^{A\to A^\prime}\otimes \id^B)(\rho^{AB})$, 
    \begin{equation}
        E_p((\mathcal{M}^{A\to A^\prime}\otimes \id^B)(\rho^{AB}))\leq S(A^{\prime} FE)_{V\omega V^\dagger}. 
    \end{equation}
    Therefore, we have 
    \begin{equation}
        E_p((\mathcal{M}^{A\to A^\prime}\otimes \id^B)(\rho^{AB})) \leq S(A^{\prime} FE)_{V\omega V^\dagger} = S(AE)_{\omega} \leq E_p(\rho) + \mu,
    \end{equation}
    which completes the proof since we can take arbitrarily small $\mu>0$. 
\end{proof}

Next, we prove that after quantum communication, entanglement of purification only increases up to $\log_2$ of the dimension of the transmitted system. 
\begin{lemma}
    \label{lem:communication_monotonicity}  
    Let $\rho^{A|B}$~\footnote{We put the partition $\cdot|\cdot$ in the superscript to explicitly specify which subsystems Alice has and which Bob does.} be a bipartite state, shared by two distant parties Alice and Bob, with $A = A^\prime \tilde{A}$.
    Suppose that system $\tilde{A}$ is transmitted from Alice to Bob, and let $\tilde{\rho}^{A^\prime |\tilde{A}B}$ denote the resulting state. 
    Then, it holds that 
    \begin{equation}
        E_p(\tilde{\rho}) \leq E_p(\rho) + \log_2\dim(\tilde{A}). 
    \end{equation}
\end{lemma}
\begin{proof}
    Fix $\mu > 0$, and let $\omega^{EA|B}$ be an extension of $\rho^{A|B}$ such that 
    \begin{equation}
        S(AE)_{\omega} \leq E_p(\rho) + \mu. 
    \end{equation}
    Additionally, let $\tilde{\omega}^{EA^\prime | \tilde{A}B}$ be the resulting state after the transmission of $\tilde{A}$ in this extension.  
    Due to the Araki-Lieb inequality, we have 
    \begin{equation}
        S(A^\prime E)_{\tilde{\omega}} \leq S(AE)_{\omega} + S(\tilde{A})_{\rho} \leq S(AE)_{\omega} + \log_2\dim(\tilde{A}). 
    \end{equation}
    Since $\tilde{\omega}^{EA^\prime | \tilde{A}B}$ is an extension of $\tilde{\rho}$, it holds that 
    \begin{equation}
        E_p(\tilde{\rho}) \leq S(A^\prime E)_{\tilde{\omega}} \leq S(AE)_{\omega} + \log_2\dim(\tilde{A}) \leq E_p(\rho) + \log_2\dim(\tilde{A}) + \mu. 
    \end{equation}
    Since we can take arbitrarily small $\mu$, this concludes the proof. 
\end{proof}

Putting Lemma~\ref{lem:local_monotonicity} and Lemma~\ref{lem:communication_monotonicity} together, we have the following bound on $E_p$. 
\begin{corollary}
    \label{cor:loq_monotonicity}
    Let $\rho^{AB}$ be a bipartite state, and let $\mathcal{M}$ be a quantum operation involving local operations and $m$-qubit/bit communication in total. 
    Then, it holds that 
    \begin{equation}
        E_p(\mathcal{M}(\rho)) \leq E_p(\rho) + m. 
    \end{equation}
\end{corollary}

\subsection{One-sided asymptotic continuity of entanglement of purification}
Here, we show a one-sided asymptotic continuity of entanglement of purification. 
\begin{theorem}[One-sided asymptotic continuity]
    \label{thm:one-side asymptotic continuity}
    Let $\rho^{AB}$ be a bipartite state satisfying $\min\{S(A)_{\rho},S(B)_{\rho}\} < \infty$. 
    For any sequence $(\sigma_n^{A^nB^n})_n$ of states satisfying 
    \begin{equation}
        \lim_{n\to\infty}\|\rho^{\otimes n} - \sigma_n\|_1 = 0,
    \end{equation}
    it holds that 
    \begin{equation}
        \limsup_{n\to\infty} \frac{E_p(\rho^{\otimes n}) - E_p(\sigma_n)}{n} \leq 0.
    \end{equation}
\end{theorem}

First, we show a weak-typical compression of quantum states. 
\begin{lemma}[Weak-typical compression]
    \label{lem:weak_typical_compression}
    Let $\rho^{AB}$ be a bipartite state with $S\coloneqq S(A)_{\rho} < \infty$. 
    Then, for any positive number $\eta > 0$, there exist a sequence $\{P_n\}_n$ of projections $P_n$ on $A^n$, a sequence $\{q_n\}_n$ of nonnegative numbers with $q_n \to 0$, and a sequence $\{\mathcal{N}_n\}_n$ of local channels on $A^n$ such that 
    \begin{align}
        \label{eq:rank_Pn}
        \rk(P_n) &\leq 2^{n(S+\eta)}, \\
        \label{eq:range_Nn}
        \supp(\mathcal{N}_n(\xi)) &\subseteq \mathrm{range}(P_n)\quad \mathrm{for\,\,any\,\,}\xi \in \mathcal{D}(\mathcal{H}_A^{\otimes n})\\
        \label{eq:weak_typical_compression_trace_distance}
        \|(\mathcal{N}_n\otimes \id^{B^n})(\rho^{\otimes n}) - \rho^{\otimes n}\|_1 &\leq 2\sqrt{q_n} + q_n. 
    \end{align}
\end{lemma}
\begin{proof}
    Let 
    \begin{equation}
        \rho^A \coloneqq \sum_{x} p(x) \ketbra{x}{x}
    \end{equation}
    be a spectral decomposition of $\rho^A$. 
    Define the one-sided weak-typical set 
    \begin{equation}
        T_n \coloneqq \{x^n: 2^{-n(S+\eta)} \leq p^{\otimes n}(x^n)\}, 
    \end{equation}
    and also define 
    \begin{equation}
        q_n \coloneqq \sum_{x^n \notin T_n} p^{\otimes n}(x^n). 
    \end{equation}
    Due to the properties of weak typicality, we have 
    \begin{align}
        \lim_{n\to\infty} q_n &= 0,\\
        |T_n| &\leq 2^{n(S+\eta)}. 
    \end{align}
    Note that $T_n$ is nonempty for all $n$. 
    Indeed, let $x_{\max}$ be a label with $p(x_{\max}) = \max_{x}p(x)$. 
    Then, it holds that 
    \begin{equation}
        S = \sum_{x}p(x)(-\log_2p(x)) \geq -\log_2p(x_{\max}). 
    \end{equation}
    Hence, we have $p(x_{\max}) \geq 2^{-S}$; that is, 
    \begin{equation}
         x^n_{\max} \coloneqq \underbrace{x_{\max} \cdots x_{\max}}_{n\,\mathrm{times}} \in T_n
    \end{equation}
    for all $n$. 

    Now, define $P_n$ as the projection onto the space corresponding to $T_n. $
    Since $T_n$ is nonempty, we can choose a unit vector $\ket{\phi_n} \in \mathrm{range}(P_n)$. 
    Define 
    \begin{equation}
        \mathcal{N}_n(\cdot) \coloneqq P_n(\cdot)P_n + \Tr[(I^{A^n}-P_n)(\cdot)]\ketbra{\phi_n}{\phi_n}. 
    \end{equation}
    By this definition, we have Eqs.~\eqref{eq:rank_Pn} and \eqref{eq:range_Nn}. 
    To show Eq.~\eqref{eq:weak_typical_compression_trace_distance}, we observe  
    \begin{align}
        \|(\mathcal{N}_n\otimes \id^{B^n})(\rho^{\otimes n}) - \rho^{\otimes n}\|_1 
        &= \|(P_n\otimes I^{B^n}) \rho^{\otimes n} (P_n\otimes I^{B^n}) + \ketbra{\phi_n}{\phi_n} \otimes \Tr_{A^n}[((I^{A^n}-P_n)\otimes I^{B^n}) \rho^{\otimes n}] - \rho^{\otimes n}\|_1 \\ 
        &\leq \|\rho^{\otimes n} - (P_n\otimes I^{B^n}) \rho^{\otimes n} (P_n\otimes I^{B^n}) \|_1 + \| \ketbra{\phi_n}{\phi_n} \otimes \Tr_{A^{n}}[((I^{A^n}-P_n)\otimes I^{B^n}) \rho^{\otimes n}]\|_1
    \end{align}
    due to the triangle inequality. We bound each term in the right-hand side. 
    First, we have 
    \begin{equation}
        \|\rho^{\otimes n} - (P_n\otimes I^{B^n}) \rho^{\otimes n} (P_n\otimes I^{B^n})\|_1 \leq 2\sqrt{q_n}
    \end{equation}
    due to Lemma~\ref{lem:gentle_projection}. 
    Next, it holds that 
    \begin{align}
        \|\ketbra{\phi_n}{\phi_n} \otimes \Tr_{A^{n}}[((I^{A^n}-P_n)\otimes I^{B^n}) \rho^{\otimes n}]\|_1
        = \Tr[((I^{A^n}-P_n)\otimes I^{B^n}) \rho^{\otimes n}] = q_n.
    \end{align}
    Therefore, we have Eq.~\eqref{eq:weak_typical_compression_trace_distance}. 
\end{proof}

Next, we show a finite-dimensional approximation of auxiliary system that appears in the characterization of entanglement of purification using extension (Lemma~\ref{lem:ep_extensions}). 
\begin{lemma}[Finite-dimensional approximation of the auxiliary system]
\label{lem:finite-dim_environment_approximation}
Let $\omega^{ABE}$ be a tripartite state such that 
\begin{align}
    \label{eq:finite-dim-environment_assumption1}
    \rk(\omega^A) &\eqqcolon d< \infty, \\ 
    \label{eq:finite-dim-environment_assumption2}
    S(AE)_{\omega} &< \infty, \\
    \label{eq:finite-dim-environment_assumption3}
    S(E)_{\omega} &< \infty. 
\end{align}
Fix $0 < \delta \leq 1/4$, and let $c > 0$ be a positive number with $S(E)_{\omega} \leq c$. 
Then, there exist a finite-dimensional system $E^\prime$ and a state $\tilde{\omega}^{ABE^\prime}$ such that
\begin{align}
    \label{eq:finite-dim-environment_result1}
    \tilde{\omega}^{AB} &= \omega^{AB},\\
    \label{eq:finite-dim-environment_result2}
    \log_2 \dim(E^\prime) &\leq \frac{c}{\delta} + 1,\\
    \label{eq:finite-dim-environment_result3}
    S(E^\prime)_{\tilde{\omega}} &\leq S(E)_{\omega},\\
    \label{eq:finite-dim-environment_result4}
    S(AE^\prime)_{\tilde{\omega}} &\leq S(AE)_{\omega} + 2r\log_2 d + g(r), \quad r\coloneqq \sqrt{\delta} + \frac{\delta}{2}.
\end{align}
\end{lemma}

\begin{proof}
    Let 
    \begin{equation}
        \omega^E \coloneqq \sum_{i\geq 1} \lambda_i \ketbra{i}{i}^E
    \end{equation}
    be a spectral decomposition of $\omega^E$ with $\lambda_1 \geq \lambda_2\geq \lambda_3\geq \cdots$. 
    Let 
    \begin{equation}
        D \coloneqq 2^{\left\lceil\frac{c}{\delta} \right\rceil}, 
    \end{equation}
    and let $P^E$ be the projection onto the space corresponding to the first (largest) $D$ eigenvalues of $\omega^E$, or onto all of $E$ if $\dim E<D$. 
    Define 
    \begin{equation}
        E^\prime \coloneqq \mathrm{range}(P^E). 
    \end{equation}
    The space $E^\prime$ is not empty; indeed, $\ket{1} \in \mathrm{range}(P^E)$. 
    In addition, since $\dim(E^\prime) \leq D = 2^{\left\lceil\frac{c}{\delta} \right\rceil}$, $E^\prime$ is finite-dimensional and in particular, 
    \begin{equation}
        \log_2 \dim(E^\prime) \leq \left\lceil\frac{c}{\delta} \right\rceil \leq \frac{c}{\delta} + 1. 
    \end{equation}
    Since $\lambda_j \leq 1/j$ for all $j\geq 1$ by definition, we have 
    \begin{equation}
        S(E)_{\omega} \geq \sum_{j > D} -\lambda_{j} \log_2 \lambda_{j} \geq \left(\sum_{j>D} \lambda_{j} \right) \log_2D \eqqcolon \lambda^{(>D)} \log_2D. 
    \end{equation}
    Since 
    \begin{equation}
        \log_2 D = \left\lceil \frac{c}{\delta} \right\rceil \geq \frac{c}{\delta}, 
    \end{equation}
    we have 
    \begin{equation}
        c \geq S(E)_{\omega} \geq \lambda^{(>D)} \frac{c}{\delta}. 
    \end{equation}
    Since $c>0$ and $\delta > 0$, 
    \begin{equation}
        \lambda^{(>D)} \leq \delta. 
    \end{equation}
    Define a channel $\mathcal{L}^{E\to E^\prime}$ on system $E$ by 
    \begin{equation}
        \mathcal{L}^{E\to E^\prime}(\cdot) \coloneqq P^E (\cdot) P^E + \Tr[(I^E - P^E)(\cdot)] \ketbra{1}{1}. 
    \end{equation}
    Define 
    \begin{equation}
        \tilde{\omega}^{ABE^\prime} \coloneqq (\id^{AB}\otimes \mathcal{L}^{E\to E^\prime})(\omega^{ABE}). 
    \end{equation}
    By definition, 
    \begin{equation}
        \tilde{\omega}^{AB} = \omega^{AB}. 
    \end{equation}
    In addition, by Lemma~\ref{lem:coarse_grained_entropy}, it holds that 
    \begin{equation}
        S(E^\prime)_{\tilde{\omega}} \leq S(E)_{\omega}. 
    \end{equation}
    We identify $E^\prime$ with its subspace of $E$.
    Moreover, with the same argument used to show Eq.~\eqref{eq:weak_typical_compression_trace_distance} in the proof of Lemma~\ref{lem:weak_typical_compression}, we have 
    \begin{equation}
        \|\tilde{\omega}^{AE^\prime} - \omega^{AE}\|_1 \leq 2\sqrt{\lambda^{(>D)}} + \lambda^{(>D)} \leq 2\sqrt{\delta} + \delta.  
    \end{equation}
    Since 
    \begin{equation}
        \rk(\omega^A) = \rk(\tilde{\omega}^A) = d < \infty
    \end{equation}
    by assumption, and $\tilde{\omega}^A=\omega^A$, we may restrict $A$ to their common $d$-dimensional support and apply Lemma~\ref{lem:continuity_conditional_entropy} to obtain
    \begin{equation}
        |S(A|E^\prime)_{\tilde{\omega}} - S(A|E)_{\omega}| \leq 2r\log_2d + g(r)
    \end{equation}
    where 
    \begin{equation}
        r \coloneqq \sqrt{\delta} + \frac{\delta}{2}. 
    \end{equation}
    From this bound, it follows that 
    \begin{align}
        S(AE^\prime)_{\tilde{\omega}} 
        &= S(E^\prime)_{\tilde{\omega}} + S(A|E^\prime)_{\tilde{\omega}} \\
        &\leq S(E)_{\omega} + S(A|E)_{\omega} + 2r\log_2d + g(r) \\
        &= S(AE)_{\omega} + 2r\log_2d + g(r), 
    \end{align}
    which completes the proof. 
\end{proof}

Now, we prove Theorem~\ref{thm:one-side asymptotic continuity} by using Lemma~\ref{lem:weak_typical_compression} and Lemma~\ref{lem:finite-dim_environment_approximation}. 
\begin{proof}[Proof of Theorem~\ref{thm:one-side asymptotic continuity}]
    Without loss of generality, we set $S \coloneqq S(A)_{\rho} < \infty$. 
    Otherwise interchange the roles of $A$ and $B$. 
    If $E_p(\sigma_n) = \infty$, it trivially holds that $E_p(\rho^{\otimes n}) - E_p(\sigma_n) \leq 0$ since $E_p(\rho^{\otimes n}) \leq S(A^n)_{\rho^{\otimes n}} = nS < \infty$. 
    In the following, we assume $E_p(\sigma_n) < \infty$.
    
    Fix $\eta > 0$, and for each $n$, choose a projector $P_n$, a nonnegative number $q_n (\to 0)$, and a local operation $\mathcal{N}_n$ as in Lemma~\ref{lem:weak_typical_compression}. 
    Define 
    \begin{equation}
        \tau_n \coloneqq (\mathcal{N}_n \otimes \id^{B^n})(\sigma_n). 
    \end{equation}
    By definition, 
    \begin{equation}
        \label{eq:rank_tau_n}
        \rk(\tau_n^{A^n}) \leq \rk(P_n) \leq 2^{n(S+\eta)}. 
    \end{equation} 
    By the monotonicity of $E_p$ under local operations, we have 
    \begin{equation}
        \label{eq:relation_eptau_epsigma}
        E_p(\tau_n) \leq E_p(\sigma_n). 
    \end{equation}
    Moreover, 
    \begin{equation}
        \label{eq:bound_E_p_tau}
        E_p(\tau_n) \leq S(A^n)_{\tau_n} \leq \log_2 \rk(\tau_n^{A^n}) \leq n(S+\eta). 
    \end{equation} 
    From the triangle inequality, the monotonicity of the trace norm, and Eq.~\eqref{eq:weak_typical_compression_trace_distance}, it follows that 
    \begin{align}
        \|\tau_n - \rho^{\otimes n}\|_1 
        &\leq\|(\mathcal{N}_n \otimes \id^{B^n})(\sigma_n) - (\mathcal{N}_n \otimes \id^{B^n})(\rho^{\otimes n})\|_1 + \|(\mathcal{N}_n \otimes \id^{B^n})(\rho^{\otimes n}) - \rho^{\otimes n}\|_1 \\ 
        &\leq \|\sigma_n - \rho^{\otimes n}\|_{1} + \|(\mathcal{N}_n \otimes \id^{B^n})(\rho^{\otimes n}) - \rho^{\otimes n}\|_1 \\
        &\leq \|\sigma_n - \rho^{\otimes n}\|_{1} + 2\sqrt{q_n} + q_n, 
    \end{align}
    and thus
    \begin{equation}
        \lim_{n\to\infty} \|\tau_n - \rho^{\otimes n}\|_1 =0.
    \end{equation}
    Later in this proof, we will use the purified distance between $\rho^{\otimes n}$ and $\tau_n$. 
    Define 
    \begin{align}
        \epsilon_n &\coloneqq P(\tau_n,\rho^{\otimes n})\\
        \delta_n &\coloneqq \min\left\{\frac{1}{4},\max\left\{\sqrt{\epsilon_n},\frac{1}{n}\right\}\right\}. 
    \end{align}
    Then, it holds that 
    \begin{align}
        \lim_{n\to\infty} \epsilon_n &= 0, \\
        \lim_{n\to\infty}\delta_n &= 0, \\
        \lim_{n\to\infty} \frac{\epsilon_n}{\delta_n} &= 0.
    \end{align}

    If $\epsilon_n=0$, then $\tau_n=\rho^{\otimes n}$ and $E_p(\rho^{\otimes n})\leq E_p(\sigma_n)$. Thus it suffices to consider indices with $\epsilon_n>0$.
    Now, fix $\mu>0$, and choose an extension $\omega_n^{A^nB^nE_n}$ of $\tau_n^{A^nB^n}$ so that 
    \begin{equation}
        \label{eq:bound_eptau}
        S(A^nE_n)_{\omega_n} \leq E_p(\tau_n) + \mu. 
    \end{equation}
    We will apply Lemma~\ref{lem:finite-dim_environment_approximation} to the state $\omega_n^{A^nB^nE_n}$. 
    The condition~\eqref{eq:finite-dim-environment_assumption1} is satisfied due to Eq.~\eqref{eq:rank_tau_n}. 
    We will show that $\omega_n^{A^nB^nE_n}$ also satisfies Eqs.~\eqref{eq:finite-dim-environment_assumption2} and \eqref{eq:finite-dim-environment_assumption3}. 
    Again from Eq.~\eqref{eq:bound_E_p_tau}, it follows that 
    \begin{equation}
        S(A^nE_n)_{\omega_n} \leq n(S+\eta) + \mu < \infty, 
    \end{equation}
    which shows Eq.~\eqref{eq:finite-dim-environment_assumption2}. 
    Moreover, by the Araki-Lieb inequality, 
    \begin{equation}
        S(E_n)_{\omega_n} 
        \leq S(A^nE_n)_{\omega_n} + S(A^n)_{\omega_n}
        =  S(A^nE_n)_{\omega_n} + S(A^n)_{\tau_n}
        \leq 2n(S+\eta)+\mu, 
    \end{equation}
    which shows Eq.~\eqref{eq:finite-dim-environment_assumption3}. 
    Then, Lemma~\ref{lem:finite-dim_environment_approximation} applies to $\omega_n^{A^nB^nE_n}$ with $\delta = \delta_n$ and $c = 2n(S+\eta) + \mu$: there exists a finite system $E_n^\prime$ and an extension $\tilde{\omega}_{n}^{A^nB^nE_n^\prime}$ of $\tau_n^{A^nB^n}$ such that 
    \begin{align}
        \log_2\dim(E_n^\prime) &\leq \frac{2n(S+\eta) + \mu}{\delta_n} + 1,\\
        \label{eq:bound_s_omega_tilde}
        S(A^nE_n^\prime)_{\tilde{\omega}_n} &\leq S(A^nE_n)_{\omega_n} + 2r_n\log_2\rk(\omega_{n}^{A^n}) + g(r_n) \leq S(A^nE_n)_{\omega_n} + 2r_nn(S+\eta) + g(r_n), 
    \end{align}
    where 
    \begin{equation}
        r_n \coloneqq \sqrt{\delta_n} + \frac{\delta_n}{2}. 
    \end{equation}
    
    By Lemma~\ref{lem:Uhlmann_extension}, 
    for the state $\tilde{\omega}_n^{A^nB^nE_n^\prime}$, there exists an extension $\tilde{\rho}_{n}^{A^nB^nE_n^\prime}$ of $\rho^{\otimes n}$ such that 
    \begin{equation}
        \|\tilde{\omega}_n - \tilde{\rho}_{n}\|_1 \leq 2P(\tilde{\omega}_n, \tilde{\rho}_{n})= 2P(\tau_n, \rho^{\otimes n}) = 2\epsilon_n. 
    \end{equation}
    Since $\tilde{\rho}_{n}^{A^nB^nE_n^\prime}$ is an extension, recalling Lemma~\ref{lem:ep_extensions}, we have
    \begin{equation}
        \label{eq:eprho_rho_tilde}
        E_p(\rho^{\otimes n}) \leq S(A^nE_n^\prime)_{\tilde{\rho}_n}. 
    \end{equation}
    We will show the energy-constrained one-sided asymptotic continuity holds between $S(A^nE_n^\prime)_{\tilde{\omega}_n}$ and $S(A^nE_n^\prime)_{\tilde{\rho}_n}$. 
    Let $H^A$ be a Hamiltonian on system $A$ given in Lemma~\ref{lem:finite_entropy_energy_constraint}. With this choice of $H^A$, we have 
    \begin{align}
        \Tr[\exp(-\beta H^A)] &< \infty\,\,\mathrm{for\,\,every\,\,} \beta > 0,\\
        E &\coloneqq \Tr[H^A \rho^A] < \infty. 
    \end{align}
    Define a new Hamiltonian $K_n^{A^nE_n^\prime}$ on system $A^nE_n^\prime$ by 
    \begin{equation}
        K_n^{A^nE_n^\prime} \coloneqq H^{A^n} \otimes I^{E_n^\prime}, 
    \end{equation}
    where 
    \begin{equation}
        H^{A^n} \coloneqq \sum_{i=1}^n H_i^{A^n} \,\,\mathrm{with\,\,} H_i^{A^n} \coloneqq \underbrace{I^A\otimes \cdots \otimes I^A}_{i-1\,\mathrm{times}} \otimes H^A \otimes \underbrace{I^A\otimes \cdots \otimes I^A}_{n-i\,\mathrm{times}}. 
    \end{equation}
    This Hamiltonian satisfies the Gibbs Hypothesis: 
    \begin{equation}
        \Tr[\exp(-\beta K_n^{A^nE_n^\prime})] = \left(\Tr[\exp(-\beta H^A)]\right)^n\dim(E_n^\prime) < \infty
    \end{equation}
    for every $\beta > 0$ since $E_n^\prime$ is finite-dimensional. 
    Additionally, since $\tilde{\rho}_n^{A^n} = (\rho^A)^{\otimes n}$, we have 
    \begin{equation}
        \Tr[K_n^{A^nE_n^\prime} \tilde{\rho}_n^{A^nE_n^\prime}] = \Tr[H^{A^n}(\rho^A)^{\otimes n}] = nE. 
    \end{equation}
    Therefore, by the energy-constrained one-sided asymptotic continuity of the von Neumann entropy (Lemma~\ref{lem:von_Neumann_entropy_one-side_asymptotic_continuity}), 
    \begin{equation}
    \label{eq:continuity_rho_tilde_omega_tilde}
    \begin{aligned}
        S(A^nE_n^\prime)_{\tilde{\rho}_n} - S(A^nE_n^\prime)_{\tilde{\omega}_n} 
        &\leq \epsilon_nF_{K_n^{A^nE_n^\prime}}\left(\frac{nE}{\epsilon_n}\right) + g(\epsilon_n) \\
        &= \epsilon_n\log_2\dim(E_n^\prime) + n\epsilon_n F_{H^A}\left(\frac{E}{\epsilon_n}\right) + g(\epsilon_n)\\
        &\leq (2n(S+\eta)+\mu)\frac{\epsilon_n}{\delta_n} + \epsilon_n + n\epsilon_n F_{H^A}\left(\frac{E}{\epsilon_n}\right) + g(\epsilon_n). 
    \end{aligned}
    \end{equation}
    For the equality, using the notation of Appendix~\ref{app:gibbs}, we have
    \begin{equation}
        \gamma_{K_n^{A^nE_n^\prime},\beta}
        =\gamma_{H^A,\beta}^{\otimes n}\otimes
        \frac{I^{E_n^\prime}}{\dim(E_n^\prime)}.
    \end{equation}
    Consequently, $\beta_{K_n^{A^nE_n^\prime}}(nx)=\beta_{H^A}(x)$ for every $x\geq0$, and entropy additivity gives
    \begin{equation}
        F_{K_n^{A^nE_n^\prime}}(nx)
        =nS\bigl(\gamma_{H^A,\beta_{H^A}(x)}\bigr)+\log_2\dim(E_n^\prime)
        =nF_{H^A}(x)+\log_2\dim(E_n^\prime).
    \end{equation}
    Taking $x=E/\epsilon_n$ proves the equality.
    Now, we derive the bound on $E_p(\rho^{\otimes n}) - E_p(\sigma_n)$. Indeed, we have 
    \begin{equation}
    \begin{aligned}
        E_p(\rho^{\otimes n}) - E_p(\sigma_n)
        &\leqby{eq:relation_eptau_epsigma} E_p(\rho^{\otimes n}) - E_p(\tau_n) \\ 
        &\leqby{eq:bound_eptau} E_p(\rho^{\otimes n}) - S(A^nE_n)_{\omega_n} + \mu \\
        &\leqby{eq:bound_s_omega_tilde} E_p(\rho^{\otimes n}) - S(A^nE_n^\prime)_{\tilde{\omega}_n} + \mu + 2r_nn(S+\eta) + g(r_n)\\
        &\leqby{eq:eprho_rho_tilde} S(A^nE_n^\prime)_{\tilde{\rho}_n}- S(A^nE_n^\prime)_{\tilde{\omega}_n} + \mu + 2r_nn(S+\eta) + g(r_n)\\
        &\leqby{eq:continuity_rho_tilde_omega_tilde}(2n(S+\eta)+\mu)\frac{\epsilon_n}{\delta_n} + \epsilon_n + n\epsilon_n F_{H^A}\left(\frac{E}{\epsilon_n}\right) + g(\epsilon_n) + \mu + 2r_nn(S+\eta) + g(r_n). 
    \end{aligned}
    \end{equation}
    Hence, 
    \begin{equation}
        \frac{E_p(\rho^{\otimes n}) - E_p(\sigma_n)}{n} \leq \left(2(S+\eta) + \frac{\mu}{n}\right)\frac{\epsilon_n}{\delta_n} + \epsilon_n F_{H^A}\left(\frac{E}{\epsilon_n}\right) + 2r_n(S+\eta) + \frac{\epsilon_n + g(\epsilon_n) + \mu + g(r_n)}{n}. 
    \end{equation}
    Here $\epsilon_nF_{H^A}(E/\epsilon_n)\to0$ follows from Lemma~\ref{lem:F_H_Gibbs_hypothesis} if $E>0$, and from $F_{H^A}(0)<\infty$ if $E=0$.
    Since the right-hand side converges to zero as $n\to\infty$, by taking the upper limit, we have 
    \begin{equation}
        \limsup_{n\to\infty}\frac{E_p(\rho^{\otimes n}) - E_p(\sigma_n)}{n} \leq 0
    \end{equation}
\end{proof}

\subsection{Proof of Theorem~\ref{thm:converse}}
    Fix a positive number $\epsilon > 0$. 
    Let $r \geq 0$ be an achievable rate satisfying 
    \begin{equation}
        E_{C,\mathrm{LO+ng\text{-}com}}(\rho) + \epsilon \geq r. 
    \end{equation}
    Since $r$ is achievable, there exist a sequence $(m_n)_n$ with $m_n = o(n)$ and a sequence $(\mathcal{E}_n \in \lo(m_n))_n$ such that
    \begin{equation}
        \lim_{n\to\infty}\|\mathcal{E}_n(\Phi_2^{\otimes \lfloor rn \rfloor}) - \rho^{\otimes n}\|_1 = 0. 
    \end{equation}
    Due to Corollary~\ref{cor:loq_monotonicity},  we have 
    \begin{equation}
        E_p(\mathcal{E}_n(\Phi_2^{\otimes \lfloor rn \rfloor})) \leq E_p(\Phi_2^{\otimes \lfloor rn \rfloor}) + m_n \leq \lfloor rn \rfloor + m_n
    \end{equation}
    for all $n$. 
    Moreover, from Theorem~\ref{thm:one-side asymptotic continuity}, there exists a sequence $(t_n)_n$ with $t_n = o(n)$ such that 
    \begin{equation}
        E_p(\rho^{\otimes n}) - E_p(\mathcal{E}_n(\Phi_2^{\otimes \lfloor rn \rfloor})) \leq t_n
    \end{equation}
    for all sufficiently large $n$. 
    Therefore, we have 
    \begin{align}
        E_{C,\mathrm{LO+ng\text{-}com}}(\rho) + \epsilon 
        &\geq r \\ 
        &\geq \frac{\lfloor rn \rfloor}{n} \\
        &\geq \frac{E_p(\mathcal{E}_n(\Phi_2^{\otimes \lfloor rn \rfloor}))}{n} - \frac{m_n}{n} \\ 
        &\geq \frac{E_p(\rho^{\otimes n})}{n} - \frac{t_n}{n} - \frac{m_n}{n}\\
        &\geq E_p^\infty(\rho) - \frac{t_n}{n} - \frac{m_n}{n}
    \end{align}
    for all sufficiently large $n$. 
    Since we can take an arbitrarily small $\epsilon$, by taking $n \to \infty$, we have 
    \begin{equation}
        E_{C,\mathrm{LO+ng\text{-}com}}(\rho) \geq E_p^\infty(\rho). 
    \end{equation}

\section{Conclusion}
\label{sec:conclusion}
In this paper, we have characterized the entanglement cost of infinite-dimensional state formation with vanishing communication per copy, assuming finite entropy on at least one side.
The regularization of entanglement of purification quantifies the entanglement required to establish the target's classical as well as quantum correlations under this communication restriction.
In particular, even separable states can have a positive formation cost: when shared randomness is not supplied for free, entanglement can be required to establish classical correlations that unrestricted classical communication could generate without entanglement.
The resulting operational picture extends beyond finite-dimensional systems: shared entanglement serves as a resource for establishing both classical and quantum correlations, and the cost of preparing a state depends essentially on the communication available.

Our proof provides techniques for controlling both the preparation cost and the effect of approximation in infinite dimensions.
A refined weak typicality argument gives a direct extension of the Lo--Popescu dilution protocol, with simultaneous control of the preparation error, entanglement consumption, and communication cost.
For the converse, local compression and finite-dimensional approximation of the auxiliary system allow us to establish one-sided asymptotic continuity of entanglement of purification.
In particular, approximations converging to many copies of a fixed target with finite entropy on at least one side cannot reduce its value by a nonvanishing amount per copy, even without an energy constraint on the approximate states.
This approach suggests a route to studying other entropic quantities defined through optimizations over auxiliary quantum systems.

The dilution protocol has a concrete implication for communication-limited entanglement manipulation.
For pure states with finite local entropy, the optimal entanglement rate achievable with unrestricted classical communication remains attainable even when communication per copy must vanish.
The presence of infinitely many populated local levels therefore does not by itself force communication to grow proportionally to the number of prepared copies.
For optical and oscillator-based quantum devices, this result provides an asymptotic benchmark for entanglement consumption under unrestricted local operations and may guide the design of state-preparation protocols under communication constraints.

An important next step is to quantify the tradeoffs between preparation error, entanglement consumption, and communication for a finite number of copies.
Identifying state families for which the required local operations admit efficient physical implementations would connect the asymptotic resource advantage to experimentally accessible protocols.
Extending the continuity method to other entropic optimizations may also help establish operational limits for further tasks in infinite dimensions.
These directions connect the mathematical challenges of infinite-dimensional quantum information with the physical resources needed to prepare and distribute quantum states.

\begin{acknowledgments}
    The author thanks Ludovico Lami and Hayata Yamasaki for helpful discussions during the early stages of this research.
    The author is supported by a Mike and Ophelia Lazaridis Fellowship, a Funai Overseas Scholarship, a Perimeter Residency Doctoral Award, and an NSERC discovery grant.  
\end{acknowledgments}

\paragraph*{Use of artificial intelligence.}
The author obtained all original results presented in this work,
developed their initial proofs, and wrote the manuscript.
The argument in the proof of Lemma~\ref{lem:weak_typical_compression}
was inspired by discussions with OpenAI's GPT-5.6 Sol.
During revision, the author used OpenAI's GPT-6 Astra for proofreading,
for refining the proofs, and for suggestions on English phrasing.
In particular, the proof of Lemma~\ref{lem:Uhlmann_extension} in its present form and the discussion in Appendix~\ref{app:yamasaki_dilution} arose from exchanges with GPT-6 Astra.
The author independently verified and revised all arguments and suggestions provided by GPT-6 Astra.
The exposition is entirely the author's own, and the author takes full responsibility for the final manuscript.

\bibliographystyle{apsrmp4-2}
\bibliography{infinite-dimensional_ep}

\appendix
\section{Gibbs hypothesis and energy-constrained one-sided asymptotic continuity of von Neumann entropy}
\label{app:gibbs}
In this section, we introduce the \textit{Gibbs hypothesis}, and review the one-sided asymptotic continuity of the von Neumann entropy under an energy constraint. 
In the following, we use the term \textit{Hamiltonian} for a positive self-adjoint operator with minimum eigenvalue zero. 
\begin{definition}[Gibbs Hypothesis]
    \label{def:Gibbs_hypothesis}
    A Hamiltonian $H$ is said to satisfy the Gibbs hypothesis if
    \begin{equation}
        \Tr[\exp(-\beta H)] < \infty
    \end{equation}
    for any $\beta > 0$.
\end{definition}

For a Hamiltonian $H$ satisfying the Gibbs hypothesis, define its Gibbs state by
\begin{equation}
    \gamma_{H,\beta}\coloneqq\frac{\exp(-\beta H)}{\Tr[\exp(-\beta H)]},
    \qquad \beta>0.
\end{equation}
Following~\cite[Sec.~5.1]{Yamasaki2025}, we parametrize the inverse temperature by the energy.
For $E>0$ (and $E<\Tr[H]/\dim\mathcal H$ in finite dimension), let $\beta_H(E)>0$ be the unique solution of
\begin{equation}
    \Tr[H\gamma_{H,\beta_H(E)}]=E.
\end{equation}
We set $\beta_H(0)=\infty$ and $\gamma_{H,\infty}=\Pi_0/\Tr\Pi_0$, where $\Pi_0$ is the projection onto $\ker H$.
In finite dimension, for $E>0$ with $E\geq\Tr[H]/\dim\mathcal H$, we set $\beta_H(E)=0$ and $\gamma_{H,0}=I/\dim\mathcal H$.
For every $E\geq0$, define
\begin{equation}
    F_H(E)\coloneqq S\bigl(\gamma_{H,\beta_H(E)}\bigr).
\end{equation}
By the Gibbs variational principle, $F_H(E)$ is the maximum entropy among states $\omega\in\mathcal D(\mathcal H)$ satisfying $\Tr[\omega H]\leq E$~\cite[Appendix~A]{Yamasaki2025}.

In \cite[Proposition~1]{Shirokov2006}, it was shown that $F_H(E)$ is finite for every finite $E\geq0$ if the Hamiltonian $H$ satisfies the Gibbs hypothesis. 
\begin{lemma}
    \label{lem:F_H_Gibbs_hypothesis}
    Let $H$ be a Hamiltonian that satisfies the Gibbs Hypothesis. Then, 
    \begin{equation}
        \lim_{x \to \infty}\frac{F_H(x)}{x} = 0. 
    \end{equation}
\end{lemma}

Under an energy constraint for a Hamiltonian with the Gibbs hypothesis, we have the one-sided asymptotic continuity of the von Neumann entropy, which was originally shown in \cite[Proposition~1]{Shirokov2023}. 
\begin{lemma}
    \label{lem:von_Neumann_entropy_one-side_asymptotic_continuity}
    Let $H$ be a Hamiltonian on system $\mathcal{H}$ with the Gibbs hypothesis. 
    Let $\rho \in \mathcal{D}(\mathcal{H})$ be a state satisfying the energy constraint 
    \begin{equation}
        \Tr[\rho H] \leq E
    \end{equation}
    with a non-negative energy $E\geq 0$. 
    Fix $\epsilon \in (0,1]$. 
    Then, for any state $\sigma \in \mathcal{D}(\mathcal{H})$ such that 
    \begin{equation}
        \|\rho - \sigma\|_1 \leq 2\epsilon, 
    \end{equation}
    it holds that 
    \begin{equation}
        S(\rho) - S(\sigma) \leq \epsilon F_H\left(\frac{E}{\epsilon}\right) + g(\epsilon), 
    \end{equation}
    where $g$ is a continuous non-decreasing function defined in Eq.~\eqref{eq:def_g}. 
\end{lemma}

In fact, if a state $\rho$ satisfies $S(\rho) < \infty$, then $\rho$ has finite mean energy with respect to some Hamiltonian satisfying the Gibbs hypothesis. 
\begin{lemma}[Lemma~19 of Ref.~\cite{Yamasaki2025}]
    \label{lem:finite_entropy_energy_constraint}
    Let $\rho \in \mathcal{D}(\mathcal{H})$ be a state with $S(\rho) < \infty$. 
    Then, there exists a Hamiltonian $H$ with the Gibbs hypothesis such that 
    \begin{equation}
        \Tr[\rho H] < \infty. 
    \end{equation}
\end{lemma}

\section{Miscellaneous Lemmas}
In this appendix, we collect auxiliary lemmas used in the proof of the converse (Theorem~\ref{thm:converse}).
\begin{lemma}
    \label{lem:gentle_projection}
    Let $\rho^{AB}$ be a bipartite quantum state. 
    Fix a positive number $\epsilon \in (0,1]$, 
    and let $\Pi^A$ be a projector on $A$ such that 
    \begin{equation}
        \Tr[\Pi^A \rho^A] \geq 1 - \epsilon. 
    \end{equation}
    Then, we have
    \begin{equation}
        \|\rho^{AB} - (\Pi^A \otimes I^B)\rho^{AB}(\Pi^A \otimes I^B)\|_1 \leq 2\sqrt{\epsilon}. 
    \end{equation}
\end{lemma}
\begin{proof}
    Set 
    \begin{equation}
        \nu \coloneqq 1 - \Tr[\Pi^A \rho^A]. 
    \end{equation}
    By definition, 
    \begin{equation}
        \label{eq:relation_nu_epsilon}
        \nu \leq \epsilon. 
    \end{equation}
    If $\nu=0$, the projection leaves $\rho^{AB}$ unchanged, so the claim is immediate. 
    If $\nu=1$, the projected operator $\Pi^A \rho^A$ is zero, and Eq.~\eqref{eq:relation_nu_epsilon} gives $\epsilon = 1$. Therefore, 
    \begin{equation}
        \|\rho^{AB} - (\Pi^A \otimes I^B)\rho^{AB}(\Pi^A \otimes I^B)\|_1 = \|\rho^{AB}\|_1 = 1 \leq 2\sqrt{\epsilon}, 
    \end{equation}
    which shows the claim. 
    Hence, in the following, we assume $0<\nu<1$.
    
    Let $\ket{\rho}^{ABR}$ be a purification of $\rho^{AB}$, and define 
    \begin{equation}
        \ket{\psi}^{ABR} \coloneqq (\Pi^A \otimes I^B \otimes I^R) \ket{\rho}^{ABR}. 
    \end{equation}
    Then, we have 
    \begin{equation}
        \braket{\rho}{\psi} = \bra{\rho}(\Pi^A\otimes I^B \otimes I^R)\ket{\rho} = \Tr[\Pi^A \rho^A] = 1-\nu. 
    \end{equation}
    Therefore, there exists a state $\ket{\phi}^{ABR}$ that is orthogonal to $\ket{\psi}^{ABR}$ such that 
    \begin{align}
        \ket{\rho}^{ABR} = \ket{\psi}^{ABR} + \sqrt{\nu}\ket{\phi}^{ABR}. 
    \end{align}
    In the orthonormal basis $\{\ket{\psi}/\|\ket{\psi}\|, \ket{\phi}\}$, we can write 
    \begin{equation}
        \ketbra{\rho}{\rho}^{ABR} - \ketbra{\psi}{\psi}^{ABR} = 
        \begin{pmatrix}
            0 & \sqrt{\nu(1-\nu)} \\ 
            \sqrt{\nu(1-\nu)} & \nu
        \end{pmatrix}. 
    \end{equation}
    Thus, we have 
    \begin{equation}
        \|\ketbra{\rho}{\rho}^{ABR} - \ketbra{\psi}{\psi}^{ABR}\|_1 = \sqrt{4\nu - 3\nu^2} \leq 2\sqrt{\nu}\leq 2\sqrt{\epsilon}. 
    \end{equation}
    By the monotonicity of the trace norm, 
    \begin{equation}
        \|\rho^{AB} - (\Pi^A \otimes I^B)\rho^{AB}(\Pi^A \otimes I^B)\|_1 \leq \|\ketbra{\rho}{\rho}^{ABR} - \ketbra{\psi}{\psi}^{ABR}\|_1 \leq 2\sqrt{\epsilon}. 
    \end{equation}
\end{proof}

\begin{lemma}
    \label{lem:coarse_grained_entropy}
    Let $\mathcal{X}$ be a finite or countably infinite set, and let $p = (p(x))_{x \in \mathcal{X}}$ be a probability distribution on $\mathcal{X}$ with $H(p) < \infty$. 
    Let $\mathcal{Y}$ be a finite nonempty subset of $\mathcal{X}$, choose $y_\star \in \mathcal{Y}$, and define a probability distribution $q = (q(y))_{y \in \mathcal{Y}}$ by 
    \begin{equation}
        q(y) = 
        \begin{cases}
            p(y) & y \in \mathcal{Y}\backslash\{y_\star\} \\
            p(y_\star) + \sum_{x \in \mathcal{X}\backslash\mathcal{Y}} p(x) & y = y_\star
        \end{cases}. 
    \end{equation}
    Then, it holds that 
    \begin{equation}
        H(q) \leq H(p). 
    \end{equation}
\end{lemma}
\begin{proof}
    The statement is proved by the following chain of inequalities: 
    \begin{align}
        H(p) 
        &= -\sum_{x \in \mathcal{X}}p(x)\log_2p(x)\\ 
        &= -\sum_{x \in \mathcal{Y}\backslash\{y_\star\}}p(x)\log_2p(x) - \sum_{x \in \{y_\star\}\cup\mathcal{X}\backslash\mathcal{Y}} p(x)\log_2p(x) \\ 
        &= -\sum_{y \in \mathcal{Y}\backslash\{y_\star\}}q(y)\log_2q(y) + \sum_{x \in \{y_\star\}\cup\mathcal{X}\backslash\mathcal{Y}} p(x)(-\log_2p(x)) \\ 
        &\geq -\sum_{y \in \mathcal{Y}\backslash\{y_\star\}}q(y)\log_2q(y) + \sum_{x \in \{y_\star\}\cup\mathcal{X}\backslash\mathcal{Y}} p(x)\left(-\log_2\left(\sum_{x \in \{y_\star\}\cup\mathcal{X}\backslash\mathcal{Y}}p(x)\right)\right) \\ 
        &= -\sum_{y \in \mathcal{Y}\backslash\{y_\star\}}q(y)\log_2q(y) - q(y_\star)\log_2 q(y_\star)\\
        &= H(q). 
    \end{align}
\end{proof}

\begin{lemma}
    \label{lem:Uhlmann_extension}
    Let $\rho^A, \sigma^A \in \mathcal{D}(\mathcal{H}_A)$ be quantum states on system $A$, and let $\sigma^{AB} \in\mathcal{D}(\mathcal{H}_A \otimes \mathcal{H}_B)$ be an arbitrary extension of $\sigma^A$ to the joint system $AB$. 
    Then, there exists an extension $\rho^{AB}_{\star}$ of $\rho^A$ such that 
    \begin{equation}
        \label{eq:Uhlmann_extension_claim}
        P(\rho^{AB}_{\star}, \sigma^{AB}) = P(\rho^A, \sigma^A). 
    \end{equation}
\end{lemma}
\begin{proof}
    We first construct a positive, possibly subnormalized operator $\tau^{AB}$ with $\tau^A\leq\rho^A$ and the desired fidelity bound. We then add a positive term to obtain the required extension of $\rho^A$.

    Choose a purification $\ket{\sigma}^{ABE}$ of $\sigma^{AB}$, and write its Schmidt decomposition as
    \begin{equation}
        \ket{\sigma}^{ABE} = \sum_i \sqrt{\lambda_i}\ket{i}^{A}\ket{u_i}^{BE},
        \qquad
        \sigma^A = \sum_i \lambda_i\ketbra{i}{i}^{A},
    \end{equation}
    where the sum runs over the strictly positive eigenvalues of $\sigma^A$ and $\{\ket{u_i}^{BE}\}_i$ is orthonormal.
    Let
    \begin{equation}
        T \coloneqq \sqrt{\rho^A}\sqrt{\sigma^A} = V|T|
    \end{equation}
    be the polar decomposition with its canonical partial isometry $V$.
    This choice of $V$ vanishes on $\ker T$ and satisfies $VV^\dagger\leq I$ and $T^\dagger V=|T|$.
    Let $\Pi_\sigma$ be the support projection of $\sigma^A$. 
    Then $V=V\Pi_\sigma$ since $\ker\sqrt{\sigma^A}\subseteq\ker T$.
    Define the possibly subnormalized vector
    \begin{equation}
        \ket{\gamma}^{ABE}
        \coloneqq \sum_i \sqrt{\rho^A}V\ket{i}^{A}\ket{u_i}^{BE}.
    \end{equation}
    To justify convergence, observe that
    \begin{equation}
        \begin{aligned}
        \|\ket{\gamma}\|^2
        &= \Tr[\ketbra{\gamma}{\gamma}]\\
        &= \sum_{i,j} \Tr\left[\sqrt{\rho^A}V\ketbra{i}{j}^AV^\dagger\sqrt{\rho^A} \otimes\ketbra{u_i}{u_j}^{BE} \right] \\
        &= \sum_i \Tr\left[\sqrt{\rho^A}V\ketbra{i}{i}^AV^\dagger\sqrt{\rho^A}\right] \\
        &=\Tr\left[\sqrt{\rho^A}V\Pi_\sigma V^\dagger\sqrt{\rho^A}\right]\\
        &=\Tr\left[\sqrt{\rho^A}VV^\dagger\sqrt{\rho^A}\right]\\
        &\leq\Tr\rho^A=1.
        \end{aligned}
    \end{equation}

    Setting $\tau^{AB}\coloneqq\Tr_E\ketbra{\gamma}{\gamma}^{ABE}$, we have
    \begin{equation}
        \tau^A
        =\sqrt{\rho^A}V\Pi_\sigma V^\dagger\sqrt{\rho^A}
        =\sqrt{\rho^A}VV^\dagger\sqrt{\rho^A}
        \leq\rho^A.
    \end{equation}
    Moreover, since $T^\dagger V=|T|$, 
    \begin{equation}
        \braket{\sigma}{\gamma}
        =\Tr\left[\sqrt{\sigma^A}\sqrt{\rho^A}V\right]
        =\Tr[T^\dagger V]
        =\Tr|T|
        =\fidelity(\rho^A,\sigma^A).
    \end{equation}
    We now construct the claimed extension $\rho^{AB}_\star$. 
    Choose any state $\beta^B\in\mathcal D(\mathcal H_B)$ and define
    \begin{equation}
        \rho_\star^{AB}
        \coloneqq \tau^{AB}+(\rho^A-\tau^A)\otimes\beta^B.
    \end{equation}
    Since $\tau^A \leq \rho^A$, $\rho_\star^{AB} \geq 0$. 
    Moreover, 
    \begin{equation}
        \Tr_B\rho_\star^{AB}=\tau^A+(\rho^A-\tau^A)=\rho^A,
        \qquad \Tr\rho_\star^{AB}=1.
    \end{equation}
    Hence, $\rho_\star^{AB}$ is an extension of $\rho^A$. 
    It also holds that 
    \begin{equation}
        \fidelity(\rho_\star^{AB},\sigma^{AB})
        \geq\fidelity(\tau^{AB},\sigma^{AB})
        \geq|\braket{\sigma}{\gamma}|
        =\fidelity(\rho^A,\sigma^A), 
    \end{equation}
    where the first inequality follows from $\rho_\star^{AB}\geq\tau^{AB}$ and the operator monotonicity of the square root and the second inequality follows from fidelity monotonicity under partial trace. 
    By the definition of the purified distance, this proves $P(\rho_\star^{AB},\sigma^{AB})\leq P(\rho^A,\sigma^A)$.
    Monotonicity under $\Tr_B$ gives the reverse inequality $P(\rho_\star^{AB},\sigma^{AB})\geq P(\rho^A,\sigma^A)$, which proves the desired equality~\eqref{eq:Uhlmann_extension_claim}.
\end{proof}

\begin{remark}
    An infinite-dimensional version of Uhlmann's theorem was previously studied in Ref.~\cite{Hou2011}.
    Here, we give an independent proof of the extension statement in Lemma~\ref{lem:Uhlmann_extension}.
\end{remark}

\section{Dilution from infinite-dimensional decoupling}
\label{app:yamasaki_dilution}
    In this appendix, we give the derivation of a dilution protocol from the infinite-dimensional decoupling~\cite{Yamasaki2026decoupling} as outlined in Remark~\ref{rem:yamasaki_dilution}.
    Let $\ket{\psi}^{AB}$ be a bipartite pure state with $S\coloneqq S(A)_\psi<\infty$.
    Apply Yamasaki's decoupling theorem~\cite[Theorem~17]{Yamasaki2026decoupling} to $\psi^A$ with a one-dimensional reference system.
    It gives finite-rank projections $\Pi_n$ on $A^n$ and isometry identifications $U_n:\Pi_n\mH_A^{\otimes n}\to\mH_{E_n}\otimes\mH_{M_n}$ such that, defining
    \begin{equation}
        p_n\coloneqq\Tr[\Pi_n(\psi^A)^{\otimes n}],\qquad
        \ket{\widetilde\psi_n}\coloneqq
        \frac{(\Pi_n\otimes I^{B^n})\ket{\psi}^{\otimes n}}{\sqrt{p_n}},\qquad
        \ket{\omega_n}^{E_nM_nB^n}\coloneqq(U_n\otimes I^{B^n})\ket{\widetilde\psi_n},
    \end{equation}
    one has 
    \begin{align}
        p_n &\to1, \\
        \epsilon_n &\coloneqq P\left(\omega_n^{E_n},\frac{I^{E_n}}{d_n}\right)\to0 \qquad d_n\coloneqq\dim(E_n),\\
        \log_2d_n& =nS+o(n),\\
        Q_n&\coloneqq\left\lceil\log_2\dim(M_n)\right\rceil=o(n).
    \end{align}
    By Uhlmann's theorem, after appending a sufficiently large local auxiliary system $G_n$ at Bob, there is an isometry $V_n:E_n'\to M_nB^nG_n$ such that
    \begin{equation}
        \ket{\chi_n}^{E_nM_nB^nG_n}\coloneqq(I^{E_n}\otimes V_n)\ket{\Phi_{d_n}},\qquad
        P\left(\ketbra{\omega_n}{\omega_n}^{E_nM_nB^n}\otimes\ketbra{0}{0}^{G_n},\ketbra{\chi_n}{\chi_n}^{E_nM_nB^nG_n}\right)=\epsilon_n,
    \end{equation}
    where $\ket{\Phi_{d_n}}^{E_nE_n^\prime}$ is a normalized maximally entangled state on $E_nE_n'$ and $E_n'$ is a copy of $E_n$.
    
    Now, we show a dilution protocol using the decoupling. 
    Alice and Bob initially shares $k_n \coloneqq \lceil\log_2d_n\rceil+s_n$ copies of Bell pairs with $s_n\coloneqq\lceil\log_2(n+1)\rceil$. 
    Alice and Bob can approximately prepare a maximally entangled state of Schmidt rank $d_n$ from the $k_n$ Bell pairs using only local operations without communication.
    Specifically, they each apply the local isometry
    \begin{equation}
        |x\rangle \mapsto
        |\lfloor x/d_n \rfloor\rangle \otimes |x \bmod d_n\rangle^{E_nE_n^\prime} \qquad (0\leq x \leq 2^{k_n}), 
    \end{equation}
    where $E_n\simeq E_n^\prime \simeq \mathbb C^{d_n}$, 
    and trace out the first register.
    Each complete block of size $d_n$ yields the desired maximally entangled state $|\Phi_{d_n}\rangle^{E_nE_n^\prime}$,
    while the remaining incomplete block, if any, has weight at most
    \begin{equation}
        \frac{d_n}{2^{k_n}} \leq \frac{1}{n+1}.
    \end{equation}
    Thus, the resulting state can be written as
    \begin{equation}
        \tilde{\Phi}_n^{E_nE_n^\prime}
        = \frac{n}{n+1} \ketbra{\Phi_{d_n}}{\Phi_{d_n}}^{E_nE_n^\prime}
        + \frac{1}{n+1} \sigma_n^{E_nE_n^\prime}
    \end{equation}
    for some density operator $\sigma_n^{E_nE_n^\prime}$, and it holds that 
    \begin{equation}
        P(\tilde{\Phi}^{E_nE_n^\prime}_n,\ketbra{\Phi_{d_n}}{\Phi_{d_n}}^{E_nE_n^\prime}) \leq \sqrt{\frac{1}{n+1}}. 
    \end{equation}
    Bob applies $V_n$ to $E_n^\prime$, sends $M_n$ to Alice using $Q_n$ qubits, and discards $G_n$.
    Alice applies $U_n^\dagger$ and embeds its range into $\mH_A^{\otimes n}$.
    Let $\rho_n$ denote the resulting state and $\rho_n^{\mathrm{id}}$ the output of the same protocol starting from $\ket{\Phi_{d_n}}$.
    For this ideal input, Bob's isometry $V_n$ produces $\chi_n$.
    The remaining operations map $\ketbra{\chi_n}{\chi_n}$ to $\rho_n^{\mathrm{id}}$ and
    $\ketbra{\omega_n}{\omega_n}\otimes\ketbra{0}{0}^{G_n}$ to $\widetilde{\psi}_n$.
    Thus, by the triangle inequality and monotonicity of the purified distance,
    \begin{equation}
    \begin{aligned}
    P(\rho_n,\psi^{\otimes n})
    &\leq P(\rho_n,\rho_n^{\mathrm{id}})
        + P(\rho_n^{\mathrm{id}},\widetilde{\psi}_n)
        + P(\widetilde{\psi}_n,\psi^{\otimes n}) \\
    &\leq P(\tilde{\Phi}^{E_nE_n^\prime}_n,\ketbra{\Phi_{d_n}}{\Phi_{d_n}}^{E_nE_n^\prime}) 
        +P\left(\ketbra{\omega_n}{\omega_n}^{E_nM_nB^n}\otimes\ketbra{0}{0}^{G_n},\ketbra{\chi_n}{\chi_n}^{E_nM_nB^nG_n}\right)
        +\sqrt{1-\left|\langle\widetilde{\psi}_n \mid \psi^{\otimes n}\rangle\right|^2}\\
    &\leq \frac{1}{\sqrt{n+1}}+\epsilon_n+\sqrt{1-p_n}
    \longrightarrow 0.
    \end{aligned}
    \end{equation}
    
    Note that if only classical communication is allowed, teleporting $M_n$ consumes an additional $Q_n$ ebits and $2Q_n$ classical bits.
    In this case, the total costs are therefore $k_n+Q_n=nS+o(n)$ ebits and $2Q_n=o(n)$ classical bits.

\end{document}